# TaiJi-Ens: Global medium-range ensemble forecasts learned directly from multi-model deterministic forecasts

Jiale Wang[2], Guihua Wang[1,*]

[1] Department of Atmospheric and Oceanic Sciences & Institute of Atmospheric Sciences, Fudan University, Shanghai, China.

[2] School of Data Science, Fudan University, Shanghai, China.

*Corresponding author: Guihua Wang (wanggh@fudan.edu.cn)

## Abstract

Probabilistic ensemble forecasts have become central to operational weather services, because decisions on hazards, energy and transport depend on the probability of an outcome rather than on a single forecast. Current global medium-range ensemble systems, numerical or machine-learned, perturb initial states, model physics or random inputs and integrate a forecast model once for every member. Here we present TaiJi-Ens, which calibrates the TaiJi multi-model forecast, a combination of physics-based and data-driven global models, into 32 global scenarios out to ten days without additional model integration. From one year of historical errors, it learns the forecast distribution jointly across variables, grid locations and lead times and assigns the values to members in one step, so each member is a coherent global scenario for the whole forecast. On 144 matched initializations in 2020, after training on 2018 and calibration on 2019, TaiJi-Ens had a lower fair continuous ranked probability score than the generative GenCast ensemble in 159 of 160 field–lead comparisons and than the operational ECMWF ensemble in all 160. The median advantage over GenCast was 10.5% at day 1 and 2.4% at day 10. The gains carried over to area means, multiday means and wind power pooled over 5,344 plants, and strong-wind forecasts within 72 hours had higher decision value than those of the ECMWF ensemble at every cost-to-loss ratio.

## Introduction

Weather forecasts guide decisions that must be made before the weather is known, from issuing warnings and scheduling power generation to routing aircraft and planning field work [1]. The value of these decisions depends on how well a forecast describes both the expected weather and its uncertainty [2,3].

Deterministic forecasts have improved steadily for decades. Numerical weather prediction gained about one day of skill per decade at lead times of 3–10 days through better models, observations and data assimilation [1]. Within the past few years, machine-learning models trained on reanalysis have moved from research benchmarks to forecasts that compete with the best numerical systems [4,5,6]. Models such as Pangu-Weather, GraphCast, FuXi and Aurora match or exceed the ECMWF high-resolution forecast for most variables and lead times and produce a ten-day global forecast in minutes on a single accelerator [7,8,9,10]. Both kinds of model nevertheless issue a single trajectory. Small errors in the initial state grow with lead time in a chaotic atmosphere [11], so a deterministic forecast cannot say how far it should be trusted, and models trained to minimize squared error smooth their forecasts towards a conditional mean at longer leads [6,12].

Ensemble forecasts address this limitation by issuing many forecasts for the same start [13,14]. Their spread indicates how confident the forecast is, their member fractions give event probabilities, and users with different costs of protective action can each decide when to act. For many users this economic value exceeds that of a single deterministic forecast [2,3,15,16]. Members also provide joint scenarios across locations and times, which are needed for quantities such as regional wind-power output [17,18]. Major forecasting centres therefore issue ensemble-based probabilities as a core operational product.

Numerical ensemble prediction has been operational since 1992. The ECMWF ensemble perturbs the initial state with singular vectors and an ensemble of data assimilations and represents model error with stochastic schemes [13,19,20], and it now runs 50 perturbed members and a control forecast at 9 km resolution [21]. The NCEP Global Ensemble Forecast System began with bred perturbations [22] and now runs 30 perturbed members on the FV3 dynamical core out to 35 days [23]. Three decades of development have made these systems the reference for medium-range probabilistic forecasting. Their spread tracks forecast error, their probabilities carry economic value for a wide range of users, and successive upgrades have improved forecasts from the large-scale circulation to tropical cyclones [2,14,23].

Machine-learned ensembles have followed. GenCast generates each member with a conditional diffusion model that iteratively denoises random noise [24]. FuXi-ENS perturbs a latent representation of the atmospheric state through a variational autoencoder trained with CRPS and a Kullback–Leibler term [25]. AIFS-ENS, operational at ECMWF since 2025, injects noise into a model trained on an almost fair CRPS [26]. These models match or exceed the ECMWF ensemble in CRPS for most variables and lead times, at a fraction of the computing cost of a numerical ensemble [24,25,26].

Numerical and learned ensembles share one construction. Each member is obtained by perturbing a forecast, through the initial state and model tendencies in numerical systems or through random noise and latent states in learned ones, and integrating the model again. The cost of an ensemble therefore grows with its size, and its quality depends on how the perturbations are designed. Numerical perturbations are built to sample fast-growing directions or analysis uncertainty rather than the errors the forecast system actually makes, so raw ensembles are often biased and underdispersive near the surface and are routinely postprocessed [27,28,29]. Learned generators are trained on several decades of reanalysis, so the distribution they learn reflects that period, and machine-learning models can smooth sub-synoptic structure and lose physical consistency [12].

Here we present TaiJi-Ens, a learned probabilistic model that turns the TaiJi multi-model forecast into 32 global scenarios of eight fields at 20 lead times out to ten days, without perturbing and integrating a weather model. Its centre is the TaiJi multi-model forecast [30]. TaiJi takes the deterministic forecasts of Pangu-Weather, GraphCast, FuXi, the IFS high-resolution forecast and the IFS-ENS mean, and for each field, location and lead it blends them with state-dependent weights fitted to the models’ recent errors, with a constraint on their sum and a small correction for the start hour [7,8,9]. TaiJi-Ens then learns the probability distribution of the residual errors of this centre. A neural network with a shared cross-field encoder predicts flow-dependent spread, skewness and tail weight at every grid point and lead from the disagreement among the input forecasts, the atmospheric state and their recent errors, which defines 32 ordered values for each field, location and lead. A second network learns how these errors co-vary across fields, and error trajectories of analogous historical forecasts supply the space–time structure. In one step, the values are paired across fields, locations and lead times into 32 members, each a coherent global scenario structured like the errors the system has actually made. All components are trained on 730 initializations from one year (2018) against ERA5 [31] and calibrated on the next (2019), so the system can be refitted on recent years as the input models and the climate change.

We evaluate TaiJi-Ens on 144 initializations in 2020 against paired forecasts from the 50-member ECMWF ensemble (IFS-ENS) and the 56-member GenCast ensemble from WeatherBench 2 [6,24], using fair and empirical continuous ranked probability scores that account for ensemble size [32,33] and both analyses as verification references [34]. Trained on one year of forecasts and run without any model integration beyond its inputs, TaiJi-Ens has lower fair CRPS than GenCast in 159 of 160 field–lead comparisons and than IFS-ENS in all 160, with 95% paired intervals excluding zero in 157 and 160 of them, respectively. Its spread-to-error ratio lies between 0.93 and 1.01 for every field and lead, and the advantage carries over to area and multiday means and to wind power pooled across 5,344 plants.

# Results

## Marginal forecast skill and verification sensitivity

All comparisons used 1.5° fields on the same 144 starts, with eight forecast fields and 20 leads from 12 to 240 hours. In the primary comparison, TaiJi-Ens and GenCast were verified against ERA5 and IFS-ENS against the zero-hour high-resolution IFS forecast, denoted HRES-fc0 [24]. GenCast provides 56 members and IFS-ENS 50, against 32 for TaiJi-Ens, and we applied the ensemble-size correction of the fair continuous ranked probability score (CRPS) [32].

TaiJi-Ens had lower fair CRPS than IFS-ENS in all 160 field–lead comparisons and than GenCast in 159 (Fig. 1). Relative to IFS-ENS, reductions ranged from 2.7% to 32.6%, and the median across fields fell from 23.8% at day 1 to 12.9% at day 5 and 5.6% at day 10. Relative to GenCast, the corresponding medians were 10.5%, 5.8% and 2.4%. The pointwise paired month-block intervals lay above zero in all 160 comparisons with IFS-ENS and in 157 with GenCast. The advantage over both baselines thus narrowed with lead time but remained at day 10. The only exception was 2-m temperature at 12 hours, for which TaiJi-Ens had 4.9% higher fair CRPS than GenCast. This early comparison depends strongly on the verifying analysis.

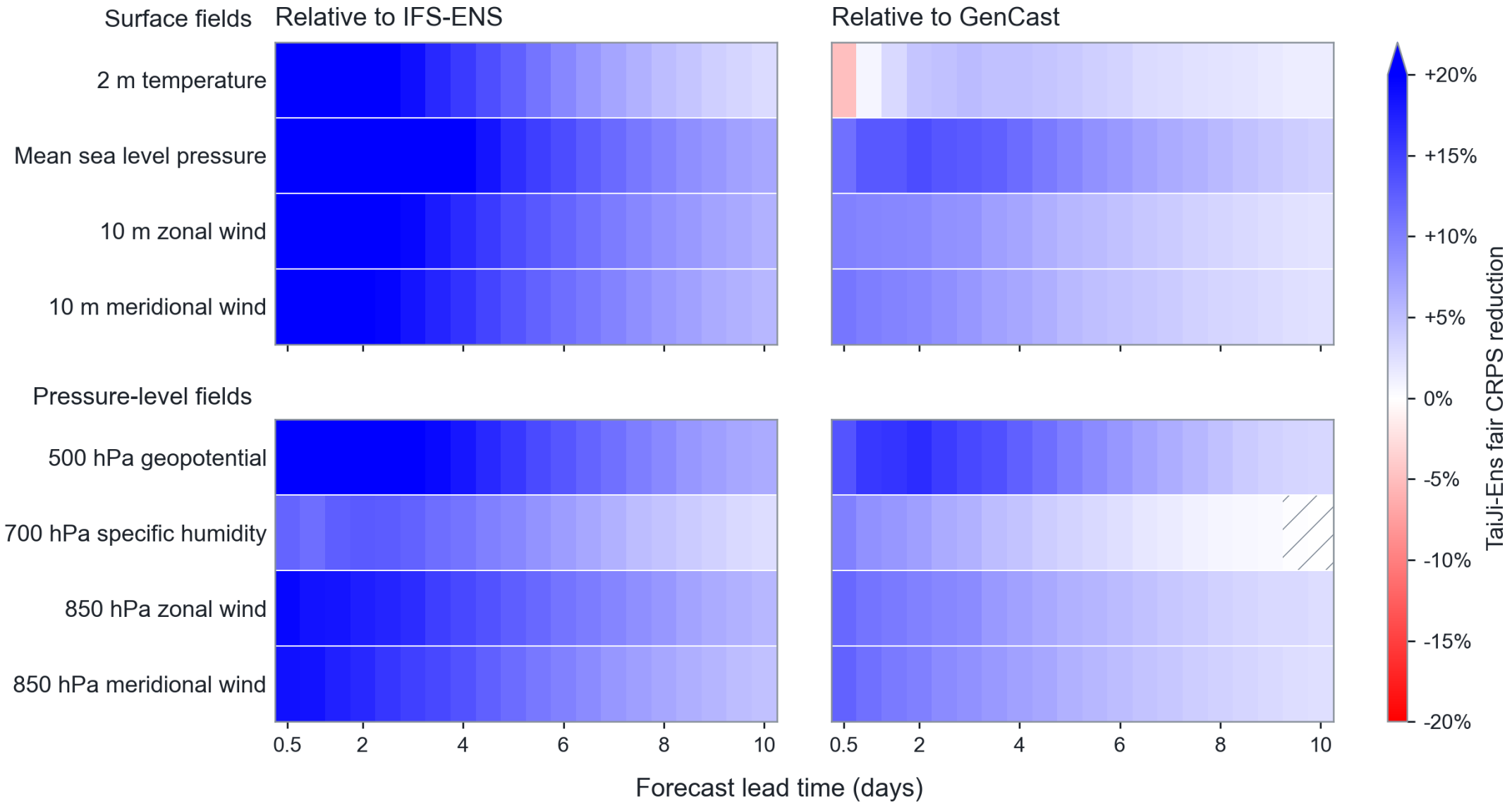

**Fig. 1. Global marginal forecast skill.** Fair CRPS reduction of TaiJi-Ens relative to IFS-ENS and to GenCast for the eight directly predicted fields at 12–240 h. TaiJi-Ens and GenCast are verified against ERA5 and IFS-ENS against HRES-fc0 on all 144 matched starts. Blue denotes lower TaiJi-Ens CRPS. Colour is saturated at ±20%. Hatching denotes a pointwise 95% paired month-block interval spanning zero.

The advantage did not depend on the score or, beyond the first few days, on the verification field. The ensemble mean had lower adjusted root mean squared error (RMSE) than both baselines in all 160 comparisons, with intervals above zero in 159 comparisons with IFS-ENS and 157 with GenCast (Supplementary Fig. 1). Empirical CRPS was lower in 160 comparisons with IFS-ENS and 152 with GenCast (Supplementary Fig. 2). Verifying all three systems against ERA5 gave the same counts of lower fair CRPS as the primary comparison. With HRES-fc0 for all three, the counts were 152 against IFS-ENS and 160 against GenCast. The eight exceptions against IFS-ENS were all at leads of 60 hours or less: 2-m temperature at 12–60 hours, and 700-hPa humidity and both 850-hPa wind components at 12 hours. The 12-hour temperature comparison was the most sensitive. Against IFS-ENS, a 56.2% reduction with ERA5 became a 56.0% increase with HRES-fc0, consistent with TaiJi-Ens being trained against ERA5 and IFS-ENS starting from the IFS analysis.

Comparisons within the TaiJi family show where the skill comes from (Supplementary Fig. 3). Under identical ERA5 verification, the full model reduced fair CRPS relative to the earlier TaiJi ensemble in all 160 comparisons, by 2.3–7.0%. Adjusted RMSE increased by 0.011% for day-5 humidity. With the centre held fixed, the full model improved on the original calibration, which uses separate field models and unmodified historical ranks, by 0.452% in fair CRPS and 0.462% in empirical CRPS on average, again in all 160 comparisons. Most of the improvement over the earlier ensemble therefore comes from the forecast centre, and the new calibration adds a smaller gain in every comparison. For scale, the day-5 fair CRPS of mean sea-level pressure was 0.99 hPa for the full model, 1.19 hPa for IFS-ENS and 1.09 hPa for GenCast (Supplementary Fig. 4).

The shared encoder in SpreadNet contributes a small part of the calibration gain. Switching it off with everything else fixed and then restoring it reduced fair CRPS by 0.046% on average (95% paired month-block interval, 0.040–0.052%) and empirical CRPS by 0.030% (0.025–0.035%), about one-tenth of the 0.452% gain over the original calibration. Fair CRPS improved in 158 of 160 comparisons. The two increases, 0.023% and 0.003%, were for 500-hPa geopotential at 12 and 24 hours. The gain grew with lead time, from 0.024% at 12–72 hours to 0.062% at 144–240 hours, where the advantage over the baselines was smallest.

## Reliability and strong-wind decisions

On average, the spread of TaiJi-Ens matched its error more closely than that of either baseline. Across eight fields and 20 leads, the mean absolute departure of the spread-to-error ratio from one was 0.018 for TaiJi-Ens, 0.034 for IFS-ENS and 0.047 for GenCast (Fig. 2). TaiJi-Ens ratios ranged from 0.93 to 1.01, compared with 0.82–1.13 across all three systems. Its ratio was closer to one than that of GenCast in 156 of 160 comparisons and than that of IFS-ENS in 91. A ratio close to one can coexist with uneven rank frequencies, as the field-specific histograms illustrate (Supplementary Fig. 5) [35,36].

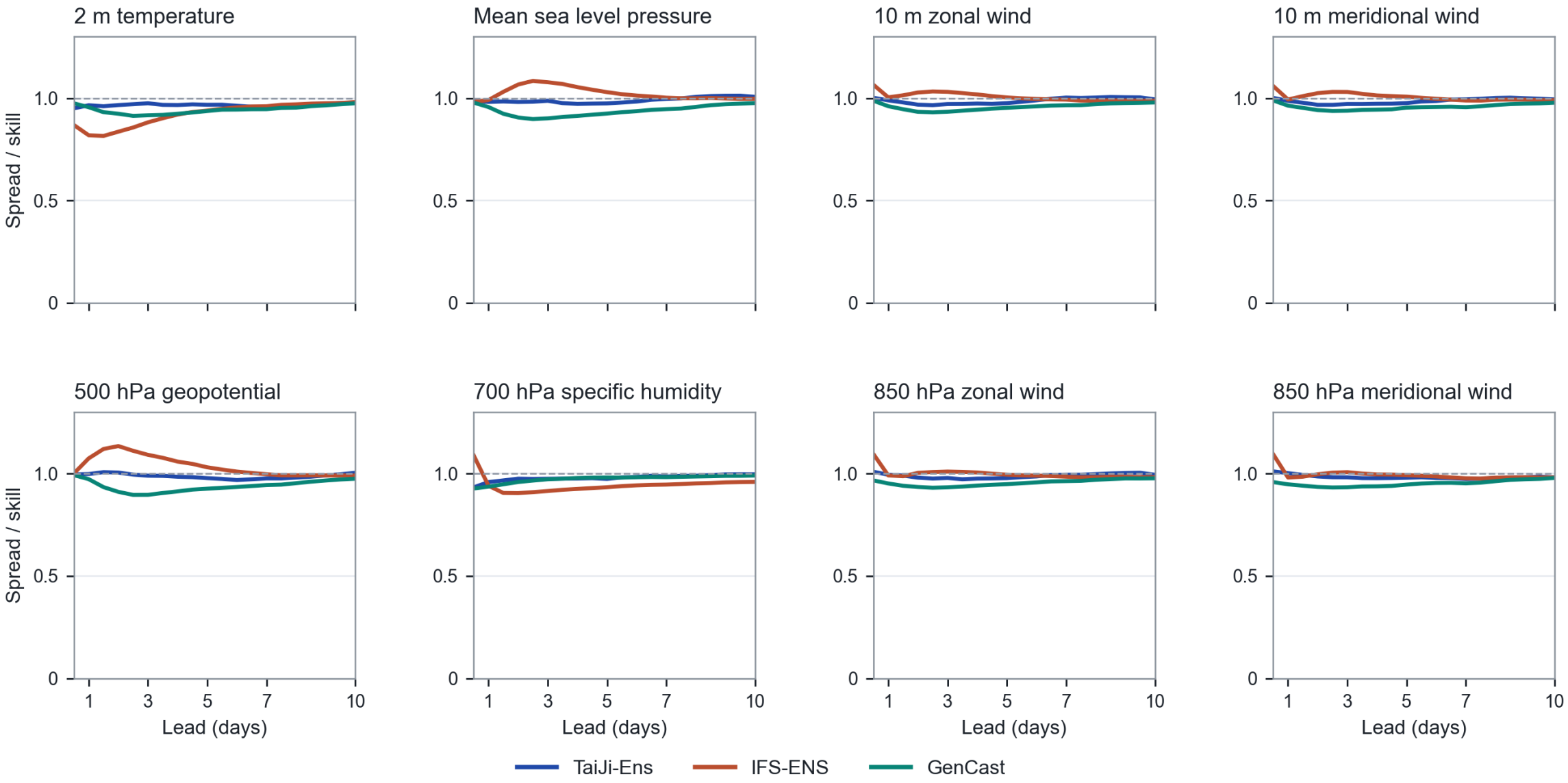

**Fig. 2. Spread and error of the ensemble mean.** Sample root-mean within-ensemble variance divided by the ensemble-size-adjusted RMSE for the eight predicted fields on 144 matched starts. One indicates matching spread and error. TaiJi-Ens and GenCast are verified against ERA5 and IFS-ENS against HRES-fc0.

Tail events were evaluated for hot and cold 2-m temperatures, strong 10-m winds and low sea-level pressure at the local 5% and 1% tails [37,38,39,40]. Across these two tail frequencies and 20 leads, TaiJi-Ens had higher fair Brier skill than IFS-ENS in all 160 comparisons and than GenCast in 113 (Supplementary Fig. 6) [41]. Relative economic value (REV) converts such probabilities into the benefit for a user who acts when the probability exceeds the ratio of the cost of action to the loss avoided [2]. For temperatures above the local 99th percentile at a 3% cost-to-loss ratio, the TaiJi-Ens advantage over IFS-ENS fell from 0.044 at day 1 to 0.014 at day 5 and 0.001 at day 7 (Supplementary Fig. 7).

For strong 10-m winds above the local 99th percentile, TaiJi-Ens had higher REV than IFS-ENS at all 160 cost-to-loss ratios at each of the six leads from 12 to 72 hours, with all pointwise paired intervals above zero (Fig. 3 and Supplementary Fig. 8). At a 3% ratio, the advantage fell from 0.060 at 12 hours to 0.030 at 72 hours. Part of the IFS-ENS value came from its larger member count. For random 32-member subsets of IFS-ENS, these differences grew to 0.082 and 0.067. Against GenCast, TaiJi-Ens led at all 160 ratios at 12 hours and at 73 at 72 hours, and at 3% its difference fell from +0.001 to −0.027.

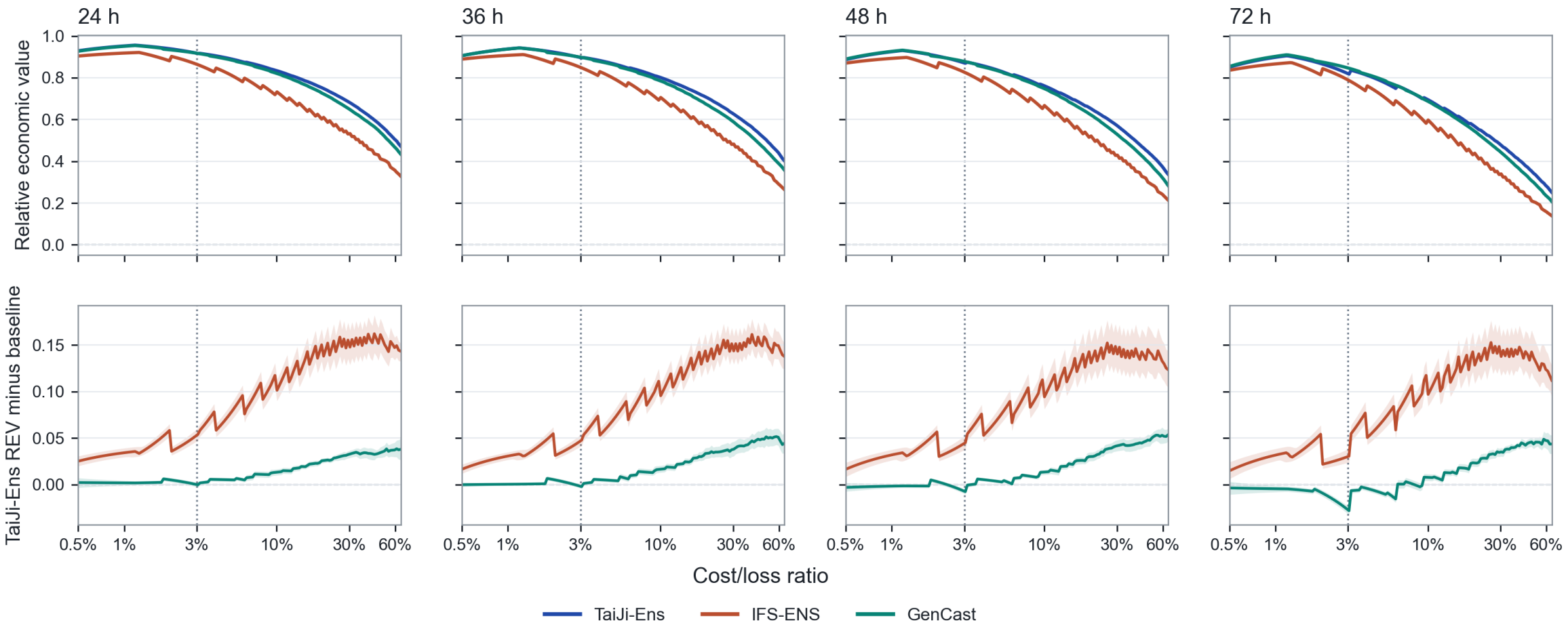

**Fig. 3. Decision value for strong-wind forecasts.** Relative economic value for 10-m winds above the local 99th percentile at lead times of 24, 36, 48 and 72 h for the three systems, with paired TaiJi-Ens minus baseline differences below. The dotted line marks the 3% cost-to-loss ratio and shading shows pointwise 95% paired month-block intervals for the differences. Thresholds and verification use ERA5 for TaiJi-Ens and GenCast and HRES-fc0 for IFS-ENS.

Beyond 72 hours, the strong-wind value of TaiJi-Ens fell below that of GenCast at most ratios and below that of IFS-ENS at low ratios. TaiJi-Ens still exceeded IFS-ENS at all tested ratios at 84 and 96 hours. At 108–240 hours it fell below IFS-ENS at 14–97 ratios per lead, all between 0.5% and 18.5%, while it exceeded IFS-ENS at every tested ratio of 25% or more. Against GenCast it fell behind at 99–160 ratios per lead from 84 hours onwards. At a 3% ratio, REV at day 5 was 0.648 for TaiJi-Ens, 0.671 for IFS-ENS and 0.730 for GenCast. At day 10 the values were 0.165, 0.293 and 0.370, respectively.

This decline reflects excess strong-wind probability. The mean forecast probability divided by the observed frequency rose from 0.99 at 12 hours to 1.05 at 72 hours, 1.20 at day 5 and 1.42 at day 10. At a 3% cost-to-loss ratio, a single exceedance among 32 members triggers action, so the excess turns directly into false alarms. The false-alarm rate of TaiJi-Ens rose from 0.017 at 12 hours to 0.055 at 72 hours and 0.222 at 240 hours, compared with day-10 rates of 0.161 for IFS-ENS and 0.112 for GenCast. The overall probability skill did not show this loss. Fair Brier skill at day 7 was 0.196, 0.141 and 0.202 for TaiJi-Ens, IFS-ENS and GenCast, respectively. Higher Brier skill than IFS-ENS therefore did not ensure greater value for users who act on small probabilities.

## Spatial and temporal aggregates and spectral fidelity

The advantage held for area means and, with exceptions at long leads, for area maxima. We assessed spatial skill on the 1.5° grid and over 4.5° tiles, including both derived wind speeds, which gave 200 field–lead comparisons at each scale (Fig. 4). TaiJi-Ens had lower fair CRPS than IFS-ENS in all 200 comparisons for grid points, tile means and tile maxima, and than GenCast in 199, 196 and 183, respectively. GenCast had lower errors for tile means of 2-m temperature at 12 hours and 700-hPa humidity at 216–240 hours. For tile maxima it led for temperature at 12 and 24 hours, humidity from 156 hours, 10-m wind speed from 180 hours and 850-hPa wind speed at 240 hours, with intervals for TaiJi-Ens skill below zero in 16 of these 17 comparisons. Together with the excess strong-wind probability, these losses suggest that at long leads members represent a tile mean well while placing too much probability on a local peak.

Wind speeds are not calibrated directly but computed from the paired wind components of each member. At individual grid points, TaiJi-Ens nevertheless improved fair CRPS for both wind speeds at all 20 leads against each baseline. Reductions ranged from 4.0% to 28.7% for 10-m speed and from 3.5% to 18.7% for 850-hPa speed against IFS-ENS, and from 0.1% to 8.8% and from 1.0% to 11.0%, respectively, against GenCast. Temporal aggregates showed the same advantage. For trailing 24-, 48- and 96-hour means, TaiJi-Ens had the lower score in all 490 eligible comparisons with IFS-ENS and in 475 with GenCast (Supplementary Fig. 9).

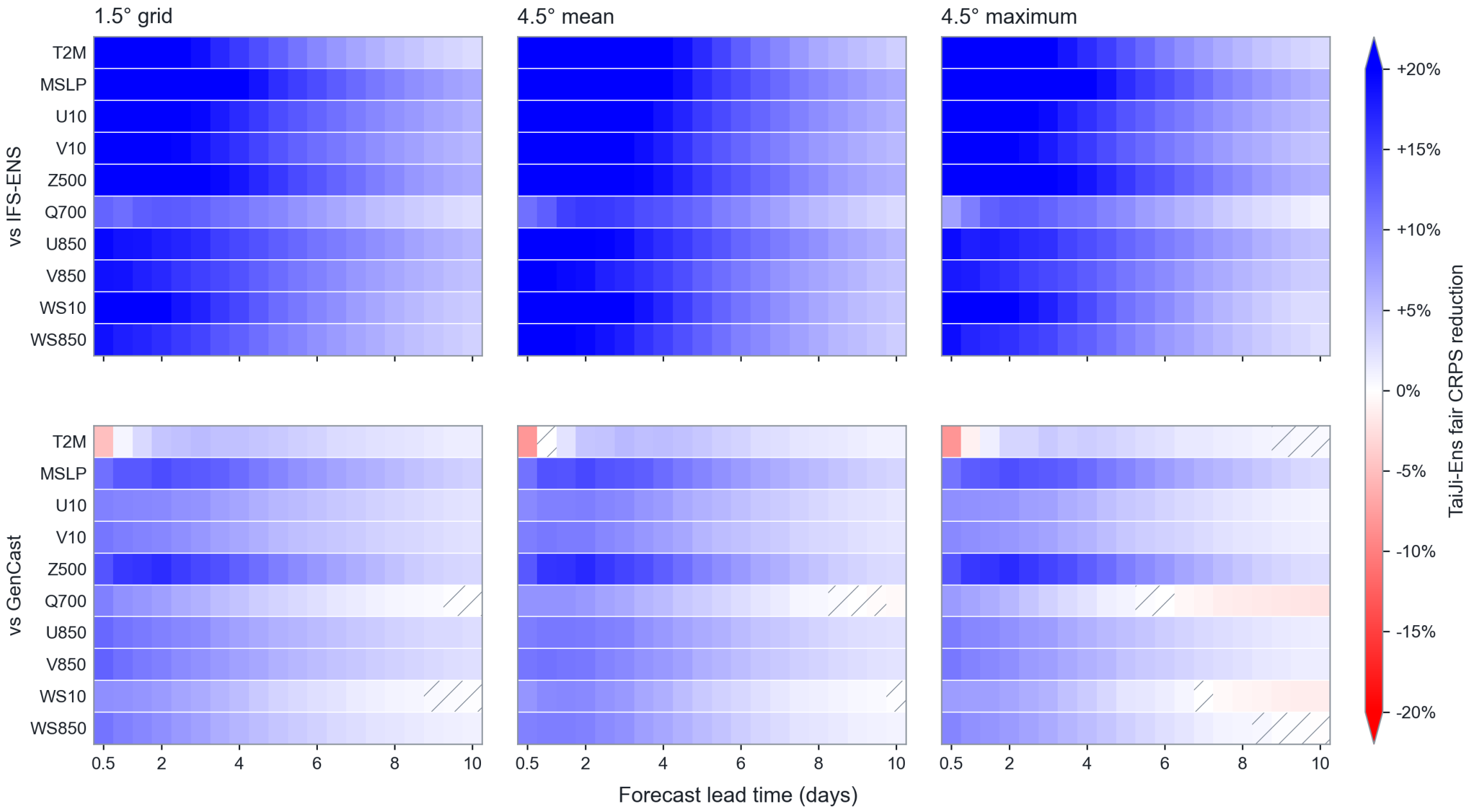

**Fig. 4. Probabilistic skill for spatial aggregates.** Fair CRPS reduction of TaiJi-Ens relative to IFS-ENS (top) and to GenCast (bottom) on the native 1.5° grid and after taking the area-weighted mean or maximum within 4.5° tiles for every member and verifying field. Hatching marks pointwise 95% paired month-block intervals that include zero. WS10 and WS850 are computed from member components before aggregation. Colour is saturated at ±20%.

The clearest spectral discrepancy was in 500-hPa geopotential (Supplementary Fig. 10). Summed over spherical harmonic degrees 25–48, the ratio of member power to ERA5 power was 0.97 at day 1, 1.12 at day 5 and 1.60 at day 10. Member power exceeded ERA5 power on all 144 starts at day 10. IFS-ENS and GenCast had ratios of 0.98 and 0.99 against their respective analyses. TaiJi-Ens ratios for 700-hPa humidity and 10-m wind speed were 1.01 and 1.05 at day 10, close to the baseline range of 0.99–1.01. Excess power alone therefore cannot explain the errors in humidity maxima.

Typhoon Chan-hom, selected after reviewing regional scores (Methods), illustrates the structure of individual members. For this storm, TaiJi-Ens had lower regional fair CRPS than both baselines for all four fields at 24, 72 and 144 h (Supplementary Fig. 11). At 72 h, the score for 850-hPa wind speed was 17.7% lower than for IFS-ENS and 17.0% lower than for GenCast. Near the storm centre the advantage did not extend to every field. Within 750 km of the centre at 144 h, TaiJi-Ens scored 26.9% higher than GenCast for humidity, 17.3% higher for pressure and 13.8% higher for geopotential. At 144 h, the mean wind-speed map retained 52% of the selected member’s global power at degrees 25–48 for TaiJi-Ens, 51% for IFS-ENS and 56% for GenCast. Supplementary Fig. 12 summarises member spectra across starts [42,43].

## Regional wind-power forecasts

The advantage carried over to wind power pooled across plants, which depends on how members pair wind speeds across locations. We converted each member’s 10-m wind speed to idealized generation at 5,344 wind plants and pooled output across neighbouring plants within circles of 120, 240 and 480 km diameter [18,44]. TaiJi-Ens had lower fair CRPS than IFS-ENS in all 60 diameter–lead comparisons, with reductions of 2.4–28.9% and intervals above zero at 19 of 20 leads for each diameter (Fig. 5). Against GenCast the score was lower in 54 of 60 comparisons, with reductions ranging from −0.5% to 12.7% and positive intervals at 13 leads per diameter. GenCast led at 204 and 216 hours for all three diameters, but the intervals for all six of these differences included zero.

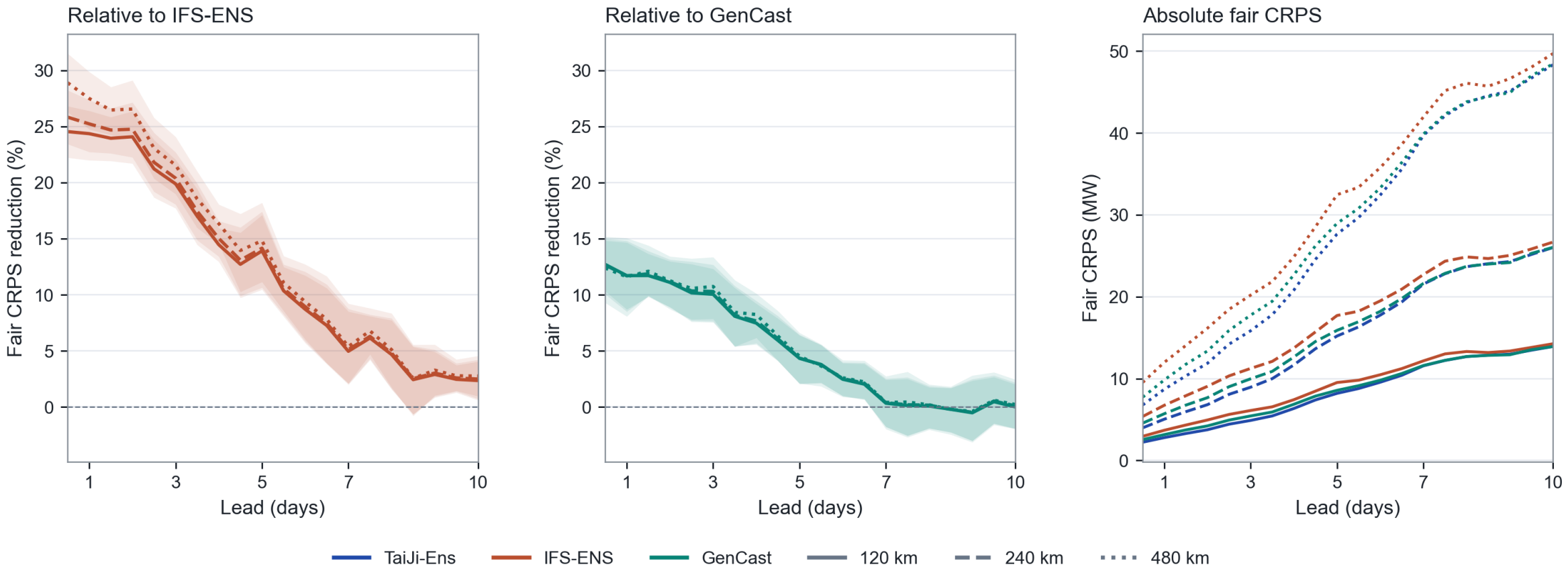

**Fig. 5. Skill for idealized wind generation pooled across plants.** Relative fair CRPS reduction of TaiJi-Ens over IFS-ENS and over GenCast (left and centre) and absolute fair CRPS (right) of power forecasts at three spatial pooling diameters. Forecasts and analysis-derived targets use the same site capacities and normalized IEC Class II turbine curve for 5,344 plants. Solid, dashed and dotted lines denote diameters of 120, 240 and 480 km. Shading shows pointwise 95% paired month-block intervals.

# Discussion

TaiJi-Ens shows that a global ensemble that outperforms both a numerical and a generative ensemble can be learned from existing deterministic forecasts and their past errors. On 144 starts in 2020 it had lower grid-point fair CRPS than GenCast in 159 of 160 field–lead comparisons and than IFS-ENS in all 160. Its members also improved scores for derived wind speeds, area means, multiday means and pooled wind power, which depend on how values are paired across fields, locations and lead times. GenCast and IFS-ENS obtain each member by perturbing and integrating a forecast model. TaiJi-Ens instead takes its centre from a multi-model combination and its uncertainty from the errors of that combination, so its 32 members need no additional model integration and only one year of training forecasts.

Most of the skill comes from the forecast centre, and the learned calibration adds a gain in every field and lead. Relative to the earlier TaiJi ensemble, the full model reduced fair CRPS by 2.3–7.0%, of which the new calibration of spread and member pairing contributed 0.452% on average. Sharing information across fields within SpreadNet added about a tenth of that, mostly at longer leads where the advantage over the baselines narrowed. Cross-field information enters twice. It helps estimate how far the 32 values should lie from their centre, then helps determine which values occur together. Only the first operation can improve a single-field grid-point score, so the scores for derived wind speeds and aggregates also reflect the second.

Because TaiJi-Ens learns from errors rather than from perturbations, it can follow changes in its inputs. The deterministic TaiJi models and every stage of TaiJi-Ens use the same split by year, with training on 2018 forecasts, calibration and selection on 2019 and testing on 2020. One year of forecasts suffices for training, so the system can be refitted when input models are upgraded or the climate shifts, and further deterministic models could be added as inputs. TaiJi uses the IFS-ENS mean, so TaiJi-Ens builds on the operational ensemble rather than replacing it, while none of its inputs comes from GenCast.

The weaknesses of TaiJi-Ens point to the limits of marginal calibration. The model can reproduce the typical error of each wind component while assigning too much probability to high wind speeds, which reduces strong-wind value beyond 72 hours and skill for tile maxima at long leads. A user who acts on a single exceedance then incurs repeated unnecessary costs, and the comparison depends on the cost-to-loss ratio and on the number of members available to trigger action (Supplementary Fig. 8). Recalibrating the wind-speed tail and evaluating it on separate dates would test whether these losses can be reduced. The excess power of individual geopotential fields at long leads also shows that a skilful ensemble mean does not guarantee realistic member structure.

The evaluation covers one test year. The 160 field–lead scores share weather systems and inputs, so the paired intervals describe variation within this cohort of 144 starts, and further years would show how stable the advantages over the two baselines are. Following the GenCast evaluation [24], we scored both baselines as issued. The wind-power experiment uses an idealized conversion from wind speed to generation, and plant telemetry would be needed to establish skill for actual production. Tropical-cyclone tracks could be evaluated with the GenCast warm-core criterion [24] once member fields of 300-hPa geopotential and a larger set of matched storms are available.

# Methods

## Forecast archives and verification fields

The TaiJi predictors use Pangu-Weather, GraphCast, FuXi, IFS-HRES and the IFS-ENS mean [7,8,9], with FuXi omitted for 700-hPa specific humidity because the field is unavailable in the input archive [30]. The frozen TaiJi networks also retain the recent ERA5 inputs and lagged model error features of the deterministic system. The forecast grid has 121 latitude points and 240 longitude points, including the poles, at 1.5° spacing. The outputs are 2-m temperature (T2M), mean sea-level pressure (MSLP), the zonal and meridional 10-m winds (U10 and V10), geopotential at 500 hPa (Z500), specific humidity at 700 hPa (Q700), and the zonal and meridional winds at 850 hPa (U850 and V850). Wind-speed magnitudes at 10 m (WS10) and 850 hPa (WS850) are computed member by member for the derived-field diagnostics.

The deterministic TaiJi models and all components of TaiJi-Ens use the same split by year. Training uses the 730 twice-daily 2018 initializations. Calibration and every selection of settings use twice-daily 2019 initializations. Forecasts initialized in 2020 are used only for testing, and the TaiJi archive contains 702 of them. The paired benchmark uses 144 complete matched starts, twelve per calendar month with six at 00 UTC and six at 12 UTC, separated by at least 24 hours, with 20 common 12-hourly lead times from 12 hours to 10 days.

IFS-ENS comprises the 50 perturbed WeatherBench 2 members and GenCast the 56 members, both at 1.5°. We align all forecasts and verification fields by initialization, valid time and grid. The primary verification uses ERA5 for TaiJi-Ens and GenCast and the six-hourly HRES-fc0 analysis proxy from WeatherBench 2 for IFS-ENS. We repeat the marginal comparison with each of these fields as a common reference. One GenCast object, 850-hPa zonal wind for the 26 November 2020 00 UTC start at 204–240 hours, was missing from the 1.5° archive. We regridded it from the native 0.25° GenCast archive with first-order conservative regridding, which reproduced the archived 192-hour field to an RMSE of $3 \times 10^{-5}$ $m\ s^{-1}$.

## Ensemble centre and marginal spread

The ensemble centre combines three frozen TaiJi predictions: the corrected state-conditioned prediction, a sum-constrained prediction and the earlier TaiJi ensemble mean. The state-conditioned prediction applies the TaiJi network’s state-conditioned combination of the input forecasts and its additive correction. We write the centre as

$$c = f_a + \beta_1(f_s - f_a) + \beta_2(f_p - f_a) + b_h . \tag{1}$$

Here $f_a$ is the state-conditioned prediction, $f_s$ is the sum-constrained prediction, $f_p$ is the earlier ensemble mean, and $b_h$ is an offset for the start hour. The blend weights depend on field, lead and grid location. We estimate candidate weights on a coarser grid with smoothed residual moments and a ridge penalty, subject to nonnegative weights, $\beta_1 + \beta_2 \leq 1$ and $\beta_2 \leq 0.45$. We also test fixed blends and candidate-specific centres. Interpolation back to the forecast grid is periodic in longitude. We select the centre and shrinkage of the bias term with area-weighted 2019 error. Global stacking weights were selected for four fields and regional weights for four fields. The start-hour bias was selected for Q700.

The ensemble centre is kept fixed during calibration. The member values of field v at a grid point and lead are obtained from 32 ordered scores $q(j)$ from a standard normal or logistic distribution, scaled by the local error scale $sv$ and reshaped by two corrections fitted during marginal calibration:

$$x(j) = c + sv \cdot s'(j) \text{ with } s'(j) = q(j) + a \cdot (|q(j)| - \mathrm{E}|q|) + b \cdot (q(j)^3 - \mathrm{E}[q^3] - \kappa q(j)), \tag{2}$$

where the absolute-value term adjusts the weight of the tails relative to the shoulders and the cubic term adjusts skewness; $\kappa = 3$ ensures that the cubic term is orthogonal to $q(j)$, so the corrections do not move the centre. Multiplying by $sv$ and adding $c$ places 32 ordered values around the centre. For specific humidity we clip negative values to zero and rescale the remaining values to restore the nonnegative centre.

The shared encoder $H$ inside SpreadNet lets the eight fields share information. It takes the 15 predictors of each field at each location on a coarser grid and adds a shared correction to each field’s private error-scale model:

$$\Delta \log sv = fv(hv + gv(H)) - fv(hv), \tag{3}$$

where $hv$ is the private projection of field v and $fv$ is its subsequent spatial and lead-time stack. The shared encoder is trained jointly for all fields and leads with a continuous ranked probability score (CRPS) loss, so the spread corrections of different fields come from the same atmospheric predictors.

The pairing of values across fields and locations follows the error structure of the system itself. The analogue library stores the joint standardized residuals of the centre for the 730 training initializations of 2018. For a target start we select 32 analogues by season and forecast descriptors and convert their residual ranks to Gaussian scores $Z$. A dependence network learns an $8 \times 8$ cross-field correction matrix $A$, bounded so that the correction remains small, and re-ranks the corrected scores:

$$Z' = (I + A)Z, \tag{4}$$

after which the 32 calibrated values are assigned to members by the new ranks within each field. Because this permutation is applied to the same 32 values at every location and lead, it preserves every marginal distribution while re-constructing the cross-field and space–time dependence of the historical errors.

The original calibration estimates the local error scale from smoothed root mean squared residuals, current model disagreement and eight field-specific convolutional networks (SpreadNet). Inputs include forecasts, recent error statistics, gradients, geographical features and indicators of season, start hour and lead. Each network projects 15 features at each location on a $31 \times 60$ grid to 48 channels. Three residual spatial layers use dilations of 1, 2 and 4. A depthwise convolution combines adjacent leads. Gaussian

CRPS was used to fit the original scale models. Selection on 2019 retained all eight networks and chose standardized normal quantiles for four fields and logistic quantiles for four.

The subsequent marginal calibration uses 16 features per field on the forecast grid, including differences among candidate forecasts, neighbourhood contrasts and the original error scale. Two 32-channel layers exchange information across the eight fields through learned off-diagonal weights. The short-range model uses lead-specific outputs and smooth local offsets. Its weight is one through 72 hours and falls linearly to zero at 144 hours, where the longer-range model takes over. All centre corrections from these layers are disabled. The remaining outputs adjust log scale, skewness and tail weight.

We also evaluated nonlinear alternatives that compress 128 concatenated features into 32 channels and project them back to eight groups of 32. We selected a model separately for leads of 12–72, 84–132 and 144–240 hours. The two 10-m wind components retained the original blend and the 850-hPa winds were selected together. To replace the blend, a candidate had to improve both empirical and fair CRPS by more than 0.025% on average over 2019, avoid any increase in either pooled score at any field and lead in the group, and increase mean absolute spread-to-error deviation by at most 0.005. Among qualifying candidates we chose the largest average 2019 improvement.

The selected alternatives covered 44 of 160 combinations. Lead-specific outputs were selected for temperature, pressure and the 850-hPa winds through 72 hours and for humidity through 132 hours. At later humidity leads the selected model added a variogram loss of order 0.5 with weight 0.2 to empirical CRPS. The remaining combinations retained the blend. These calibration parameters were fixed before the following experiment.

Inside SpreadNet we concatenate the eight sets of 15 predictors at each coarse grid point and lead. A shared $1 \times 1$ convolution maps 120 channels to 48, followed by a SiLU activation and a second $1 \times 1$ convolution to 384 channels. We split this output into eight 48-channel blocks, apply $0.4 \tanh$ to each and add the result to the corresponding private input projection before its first spatial layer. Each field retains its own spatial layers, lead convolution and output weights. We interpolate the change in log scale to the forecast grid with periodic longitude and add it to the fixed marginal calibration. Zero initialization of the final shared projection recovers the original scale at full input precision (Fig. 6b).

Each shared encoder has 24,624 trainable parameters. We fitted two copies with different random seeds for five epochs using AdamW, batches of four starts and a one-cycle learning rate peaking at 0.002. For each start and lead we sampled one longitude per group of eight in every latitude row, giving 3,630 locations shared across fields. We minimized area-weighted empirical CRPS in units of the field- and lead-specific mean error scale with a penalty of 0.005 times the mean squared log-scale change. We averaged the two log-scale changes. Of four multipliers (0.25, 0.50, 0.75 and 1), the full adjustment gave the largest average relative improvement across both CRPS definitions on the 2019 starts. Zero was reserved for the ablation. All scores reported for 2020 use the full grid.

We use 32 standardized quantiles $q$ at probabilities $(j - 0.5)/32$ for $j = 1, \ldots, 32$. Two zero-mean adjustments change their shape. The first uses the centred absolute value of $q$ and the second uses $q^3$ after subtracting its projection onto $q$ and its mean. Multiplying these adjusted quantiles by the local scale and adding the centre gives the member values. For specific humidity we clip negative values to zero and rescale the remaining values to restore the nonnegative centre.

## Assigning values to ensemble members

The analogue library comprises the joint standardized ERA5-minus-centre residuals for the 730 training initializations of 2018. Residuals are divided by each case’s estimated scale and clipped at $\pm 20$ before storage. The library stores the same starts across all locations, leads and fields. Each case is described by the pooled multi-model mean and spread for each field at 12, 48, 120 and 240 hours on a $4 \times 8$ grid. We remove the calendar-conditioned mean of these descriptors using a 26-day Gaussian window, standardize the anomalies using the library statistics and clip the normalized values at $\pm 4$.

The selection score combines the squared cyclic day-of-year difference divided by 47 days squared and 1.8 times the mean squared difference between the standardized descriptors. We select 32 analogues with the same UTC start hour as the target, using a minimum separation of two days among selected starts. The resulting residual ranks give the initial permutation. During training we exclude analogues within ten days of the target start. The same 32 templates are used across variables and leads.

We convert the historical ranks to standard normal quantiles. A separate network with 128 inputs and 32 hidden units predicts an $8 \times 8$ matrix whose diagonal is zero and whose other entries are bounded by 0.12. We add the product of this matrix and the rank-derived vectors to the original vectors and rank the results anew within each field. The new ranks assign each of the 32 calibrated values exactly once. Training uses a multivariate energy score, a variogram score of order 0.5 over the 28 field pairs [45] and a penalty on the squared matrix entries. We use exact sorting in the forward pass and a continuous approximation for the gradient. The pairing network is fixed in the encoder comparison (Fig. 6c).

## Continuous scores, reliability and bootstrap intervals

For an ensemble of $M$ members and verification $y$, fair CRPS is the mean absolute distance to $y$ minus half the mean ensemble pairwise distance [32,46,47]. For the pairwise term we use only distinct member indices, so its coefficient for the sum over unordered pairs is $1/[M(M - 1)]$. Empirical CRPS replaces this coefficient with $1/M^2$. For the ensemble mean we subtract the unbiased within-ensemble variance divided by $M$ from the squared error, aggregate and take the square root to obtain adjusted RMSE. These finite-ensemble corrections account for member count under the usual sampling assumptions. With fixed marginal quantiles, TaiJi-Ens members do not meet the independent sampling assumption. We therefore present empirical scores alongside fair scores.

We weight grid points by spherical cell area and use the same matched starts at each lead. The spread-to-error ratio is the root mean within-ensemble variance divided by the adjusted RMSE. Area-weighted rank frequencies are divided by the expected frequency under a uniform rank distribution. For verification ties we divide the rank weight equally across the admissible positions. For CRPS and RMSE, relative skill is $100 \times (1 - \text{TaiJi-Ens score} / \text{baseline score})$, computed separately for the IFS-ENS and GenCast baselines, with positive values favouring TaiJi-Ens. The uncertainty intervals are pointwise 2.5th and 97.5th percentiles of 4,000 paired bootstrap replicates grouped by initialization calendar month. Each replicate resamples the 12 months as blocks, maintaining all forecasts within a sampled month and the paired systems together. We report pointwise intervals without multiplicity adjustment. To summarize changes relative to the internal controls we average the 160 percentage reductions with equal weight, recomputing this average in each replicate. The original calibration uses the same centre with field-specific spread models and historical ranks. The encoder ablation keeps all subsequent calibration and member ordering fixed.

## Scenario example, aggregated scores and spectra

After reviewing regional scores, we selected Chan-hom to illustrate forecasts from 12 UTC on 5 October 2020. At 24, 72 and 144 h, IBTrACS v04r01 recorded winds of 50, 70 and 35 kt, respectively [48]. We scored the map area (0–63° N, 90–180° E) and grid points within 750 km of each best-track position. For display, we divided each member’s regional RMSE by the within-system median for that field and lead. We averaged the 12 ratios equally and used the lowest-scoring member for all maps and spectra of that system.

For area aggregation we calculate the area-weighted mean or maximum over each nominal 4.5° tile for each member and the verifying field, then score the resulting scalar forecast with fair CRPS, weighting tiles by area. On the native 1.5° grid both statistics reduce to the grid-point scores. The meridional width of the 4.5° tile is about 500 km, close to the largest wind-power pooling diameter of 480 km. The 10-m and 850-hPa wind speeds are computed from the components within each member and each verifying field before scoring. Temporal averages use trailing windows of 24, 48 and 96 hours, with member and analysis values averaged at the common 12-hourly steps. Power spectra use spherical harmonic degrees 1–48. For each of the 144 starts we evaluate the member fields at days 1, 5 and 10 using eight evenly spaced member indices from each ensemble. The plotted member spectrum averages the summed power over orders at each degree and is compared with the spectra of the ensemble mean and the verifying analysis.

## Rare events and economic value

At each grid location we estimate the 5% and 1% tail thresholds separately for ERA5 and HRES-fc0. The reference sample consists of 743 six-hourly 2020 analysis timestamps after excluding every scored valid time from the 144 forecasts. Of those timestamps, 732 are at 06 or 18 UTC. The thresholds characterize this held-out sample, with about seven observations per grid cell in each 1% tail. The events are high and low 2-m temperature, high 10-m wind speed and low mean sea-level pressure. We use the fraction of members crossing the threshold as the event probability. The fair Brier score subtracts $p(1 - p)/(M - 1)$ from the squared probability error, with $p$ the member fraction. Brier skill uses a reference probability equal to the observed area-weighted event frequency by lead. TaiJi-Ens and GenCast use ERA5 thresholds and IFS-ENS uses HRES-fc0 thresholds. GenCast estimated its more extreme thresholds from six-hourly 2016–2022 analyses [24].

The cost–loss model charges a cost C for acting and a loss L when the event occurs without action [2]. We act when the forecast event probability exceeds C/L and evaluate 160 cost-to-loss ratios from 0.005 to 0.65. REV normalizes the expected expense reduction relative to a climatological action rule by the reduction attainable under perfect information. Pointwise 95% intervals for the REV difference use 4,000 paired month-block bootstrap replicates. For the 32-member sensitivity we use the exact hypergeometric probability of each possible exceedance count for a random subset of 32 of the 50 IFS-ENS or 56 GenCast members, conditional on the full ensemble count, and recompute the expected expense with the corresponding subset probabilities. Probability bias is the mean forecast event probability divided by the observed event frequency, and hit and false-alarm rates at a given ratio follow from the same exceedance counts.

## From weather forecasts to joint scenarios

TaiJi-Ens blends three frozen TaiJi predictions [30] (a state-conditioned prediction, a sum-constrained prediction and the earlier ensemble mean) and corrects for start-hour bias where needed (Fig. 6a). Within SpreadNet, a shared encoder combines predictors from eight fields before each field’s spatial and temporal layers estimate a spread correction (Fig. 6b). Calibration adjusts skewness and tail weight while keeping the centre fixed.

We select 32 historical forecasts by weather pattern and season [49,50,51]. A learned cross-field correction to their error ranks assigns the 32 local values to members (Fig. 6c). This preserves each marginal distribution but can change the wind speeds obtained by pairing the two wind components.

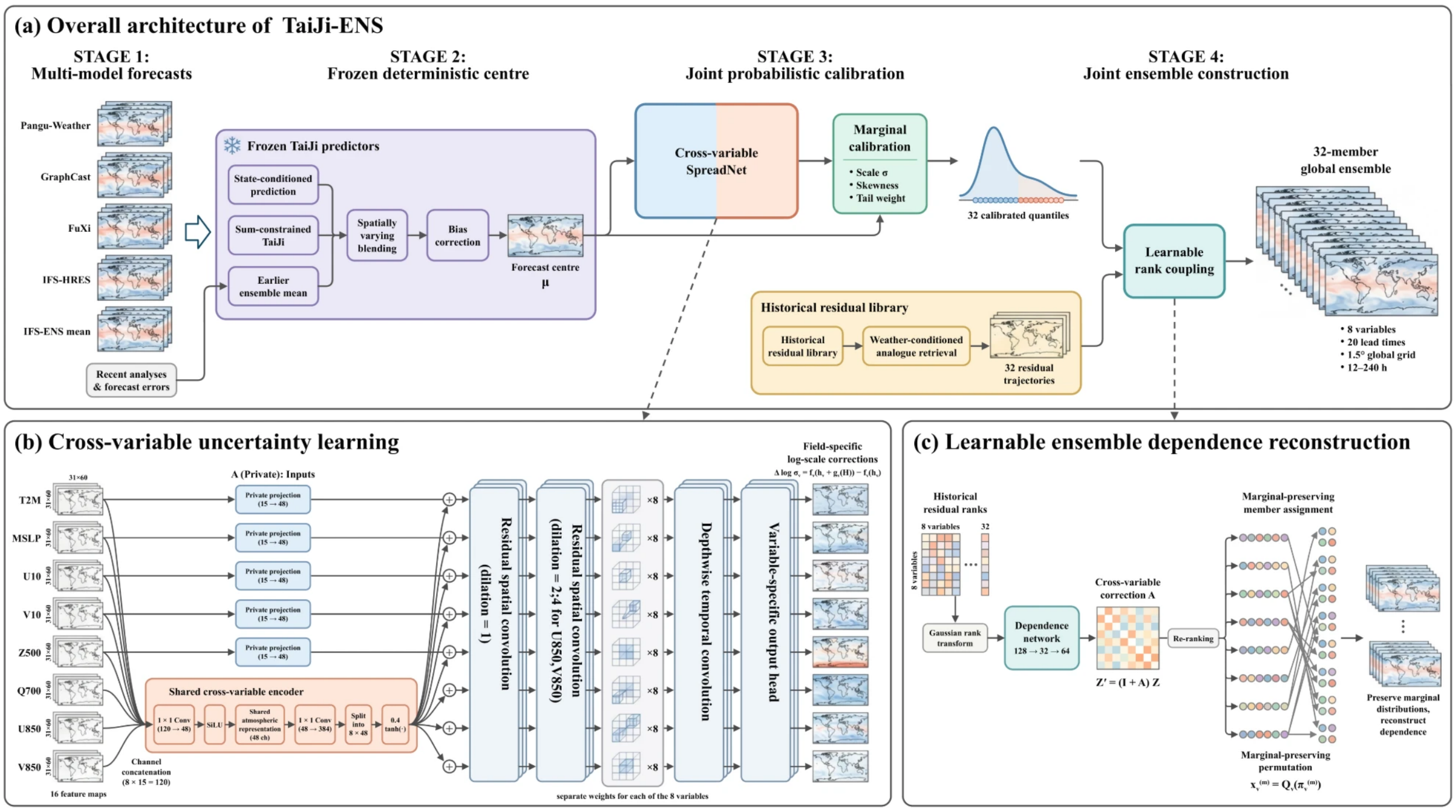

**Fig. 6. Architecture of TaiJi-Ens.** a, Three frozen TaiJi predictions (state-conditioned, sum-constrained and earlier ensemble mean) determine the forecast centre. Marginal calibration places 32 ordered values around it at each grid point and lead. b, Each of the eight fields has a private projection. The shared encoder combines 15 predictors per field and adds a field-specific correction before the spatial convolutions (dilations 1, 2 and 4) and the lead-time convolution. c, Forecast features determine the correction matrix $A$. Historical residual ranks provide the Gaussian scores $Z$. Re-ranking $(I + A)Z$ assigns the calibrated values to members without changing any marginal distribution.

## Idealized wind generation

We use the capacity and location of 5,344 wind plants from the WRI Global Power Plant Database, version 1.3.0 [52]. We bilinearly interpolate each member’s 10-m wind speed to the plants and apply the normalized IEC Class II turbine power curve from the WIND Toolkit [53]. The cut-in, rated and cut-out speeds are approximately 3, 14 and 25 $m\ s^{-1}$. We multiply by nameplate capacity and sum over plants within circles of diameter 120, 240 and 480 km, using centres from a refined icosahedral grid. The three diameters yield 3,586, 7,614 and 15,707 nonempty pools. The same transformation applied to each verifying wind analysis provides the target. We average the resulting fair CRPS across the nonempty pools.

# Data and code availability

The IFS-ENS forecasts, GenCast forecasts and HRES-fc0 reference fields are distributed through WeatherBench 2 [6]. ERA5 is available through the Copernicus Climate Data Store [31]. The TaiJi input forecasts were produced for the companion study [30]. The TaiJi-Ens forecast reconstruction, calibration and evaluation scripts, paired score records and figure source files will be deposited in a public repository with a persistent identifier upon publication [54].

# Supplementary Figures

**2020 initializations (UTC)** 1 Jan 00, 3 Jan 12, 6 Jan 00, 10 Jan 12, 13 Jan 00, 15 Jan 12,

18 Jan 00, 20 Jan 12, 23 Jan 00, 26 Jan 00, 28 Jan 12, 31 Jan 12,

3 Feb 00, 5 Feb 12, 7 Feb 12, 10 Feb 00, 12 Feb 12, 15 Feb 00,

17 Feb 12, 20 Feb 00, 22 Feb 00, 24 Feb 12, 27 Feb 00, 29 Feb 12,

3 Mar 00, 6 Mar 00, 8 Mar 12, 10 Mar 12, 13 Mar 00, 15 Mar 12,

18 Mar 00, 20 Mar 12, 23 Mar 12, 26 Mar 00, 28 Mar 12, 31 Mar 00,

1 Apr 12, 3 Apr 00, 5 Apr 12, 8 Apr 00, 10 Apr 12, 13 Apr 00,

16 Apr 00, 18 Apr 12, 21 Apr 00, 23 Apr 00, 25 Apr 12, 28 Apr 12,

1 May 00, 3 May 12, 6 May 00, 10 May 12, 13 May 00, 15 May 12,

18 May 00, 20 May 12, 23 May 00, 26 May 00, 28 May 12, 31 May 12,

3 Jun 00, 5 Jun 12, 8 Jun 00, 10 Jun 12, 13 Jun 00, 14 Jun 12,

16 Jun 00, 18 Jun 12, 21 Jun 00, 23 Jun 00, 25 Jun 12, 28 Jun 12,

1 Jul 00, 3 Jul 12, 6 Jul 00, 10 Jul 12, 13 Jul 00, 15 Jul 12,

18 Jul 00, 20 Jul 12, 23 Jul 00, 26 Jul 00, 28 Jul 12, 31 Jul 12,

3 Aug 00, 5 Aug 12, 8 Aug 00, 10 Aug 12, 13 Aug 00, 14 Aug 12,

16 Aug 00, 18 Aug 12, 21 Aug 00, 23 Aug 12, 26 Aug 12, 29 Aug 00,

1 Sep 00, 3 Sep 12, 6 Sep 00, 8 Sep 12, 10 Sep 12, 13 Sep 00,

15 Sep 12, 18 Sep 00, 20 Sep 12, 23 Sep 00, 26 Sep 00, 28 Sep 12,

1 Oct 00, 3 Oct 12, 5 Oct 12, 8 Oct 00, 10 Oct 12, 13 Oct 00,

16 Oct 00, 18 Oct 12, 21 Oct 00, 23 Oct 12, 26 Oct 12, 29 Oct 00,

1 Nov 00, 3 Nov 12, 6 Nov 00, 8 Nov 00, 10 Nov 12, 13 Nov 00,

15 Nov 12, 18 Nov 00, 20 Nov 12, 23 Nov 12, 26 Nov 00, 28 Nov 12,

1 Dec 00, 2 Dec 00, 3 Dec 12, 5 Dec 12, 6 Dec 12, 8 Dec 00,

9 Dec 12, 11 Dec 00, 12 Dec 00, 13 Dec 12, 15 Dec 00, 16 Dec 12.

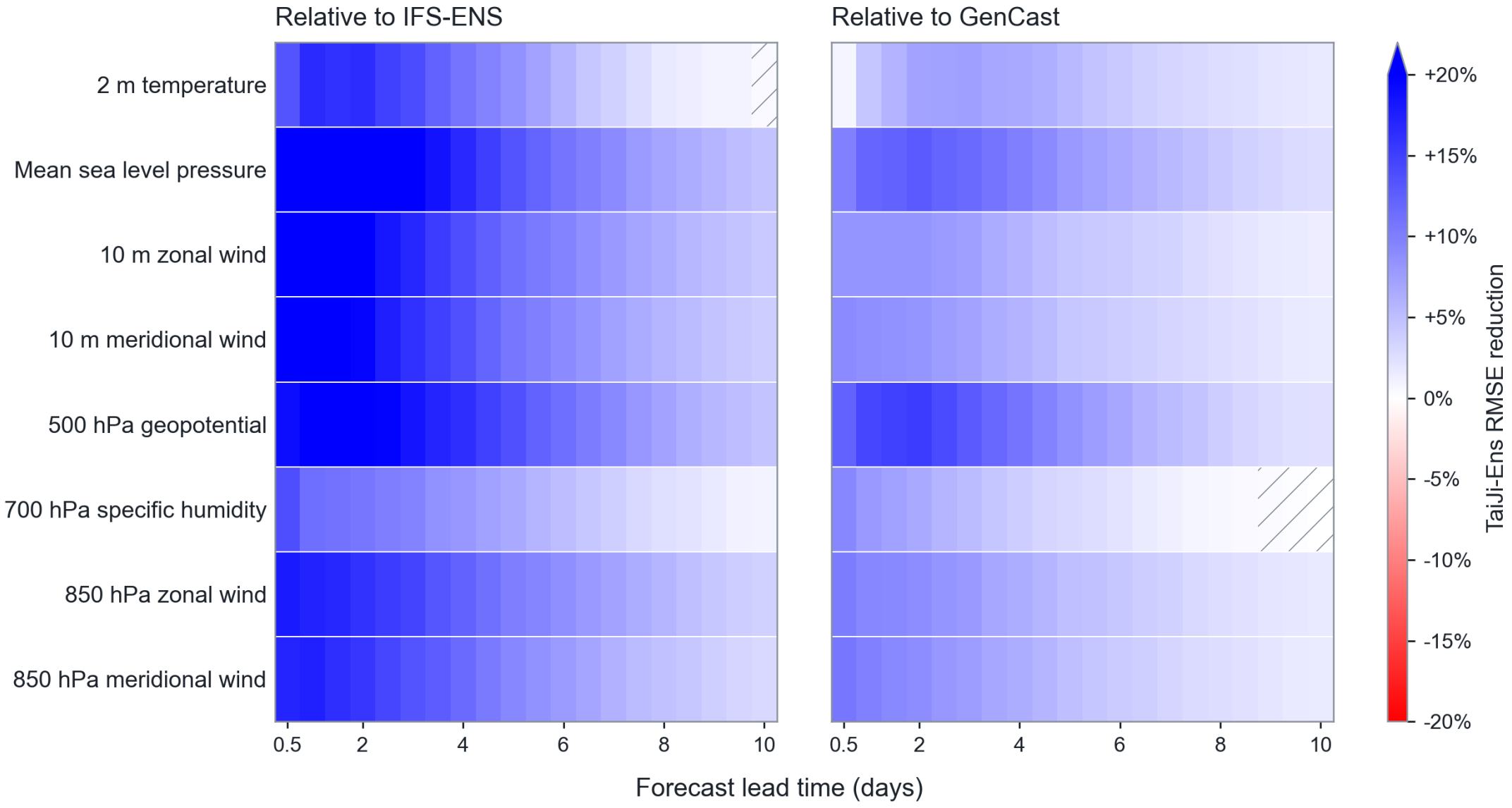

**Supplementary Fig. 1. Ensemble-mean accuracy.** Relative reduction in ensemble-size-adjusted RMSE of TaiJi-Ens over IFS-ENS and over GenCast for all eight forecast fields and 20 leads. Hatching indicates a pointwise 95% paired month-block interval spanning zero. Colour is saturated at ±20%.

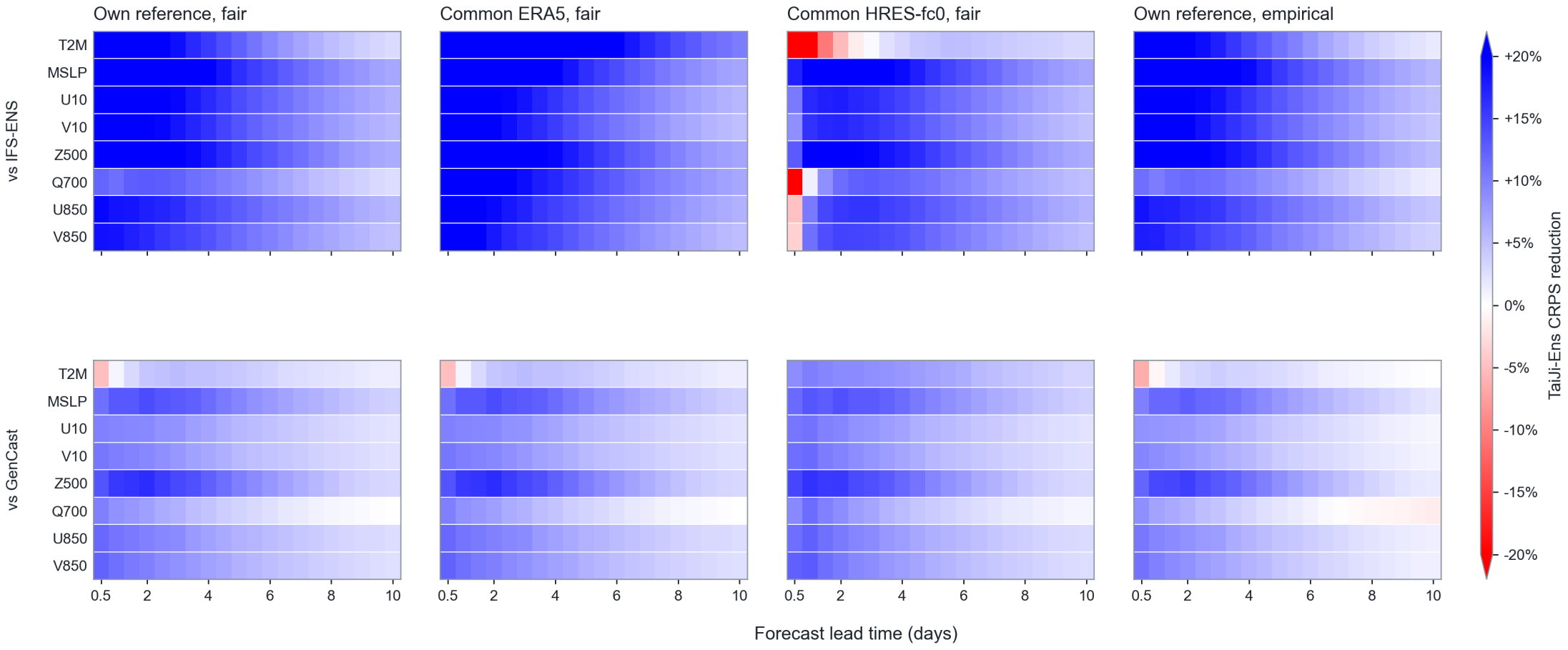

**Supplementary Fig. 2. Sensitivity of CRPS to verification analysis and score.** All panels use the same 144 starts. The separate-analysis fair scores are repeated with common ERA5 and with common HRES-fc0, and the last column uses empirical CRPS with separate analyses. The upper and lower rows compare TaiJi-Ens with IFS-ENS and with GenCast. Separate analyses are ERA5 for TaiJi-Ens and GenCast and HRES-fc0 for IFS-ENS. Positive values favour TaiJi-Ens.

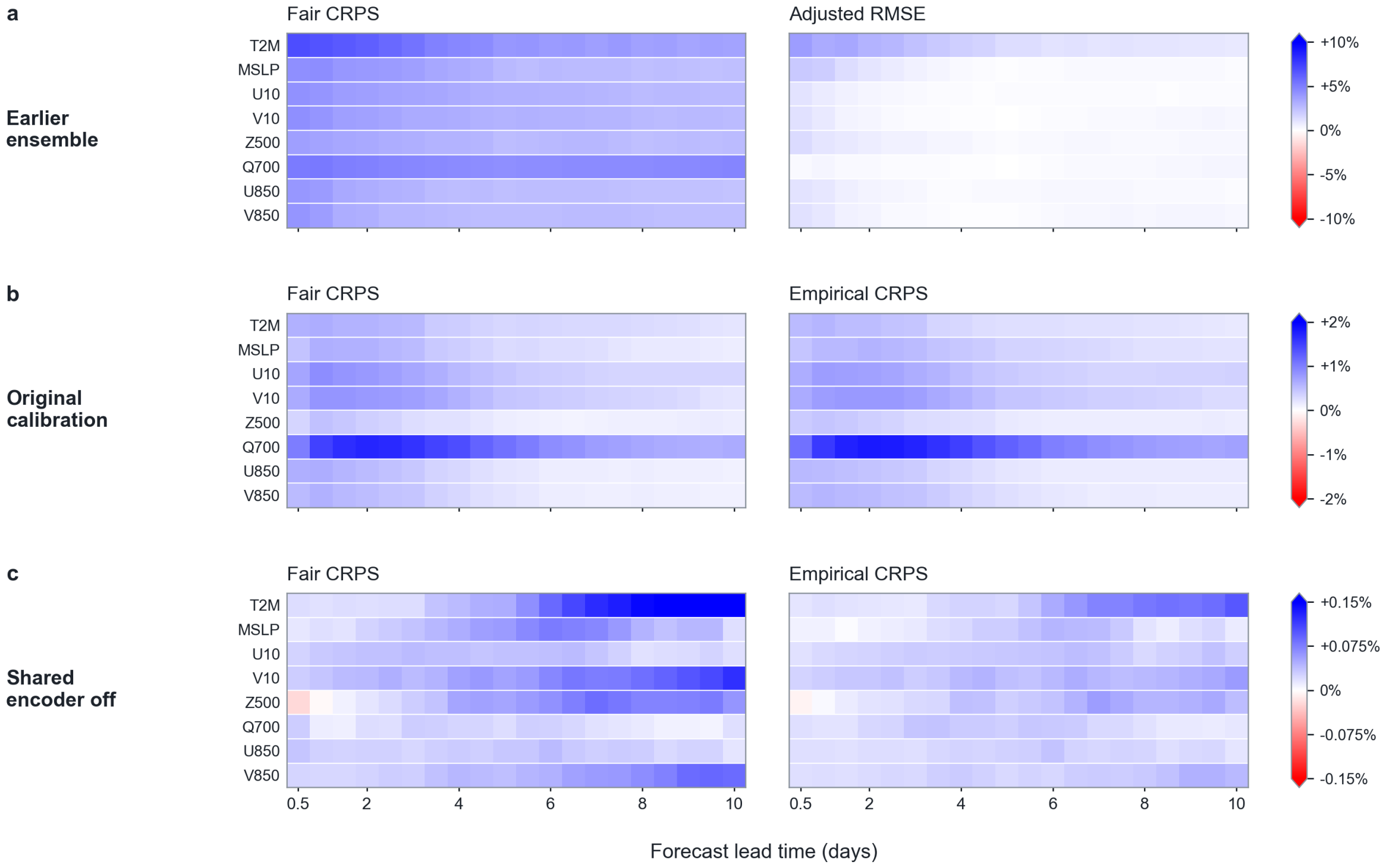

**Supplementary Fig. 3. Comparisons within the TaiJi model family.** a, Fair CRPS and adjusted RMSE reductions relative to the earlier ensemble. b, Fair and empirical CRPS reductions relative to the original field-specific calibration. c, The same scores with only the shared encoder in SpreadNet disabled in the control, holding the ensemble centre and rank correction fixed. Each row uses a different scale. Blue favours the full model. All comparisons use ERA5 and the same 144 starts.

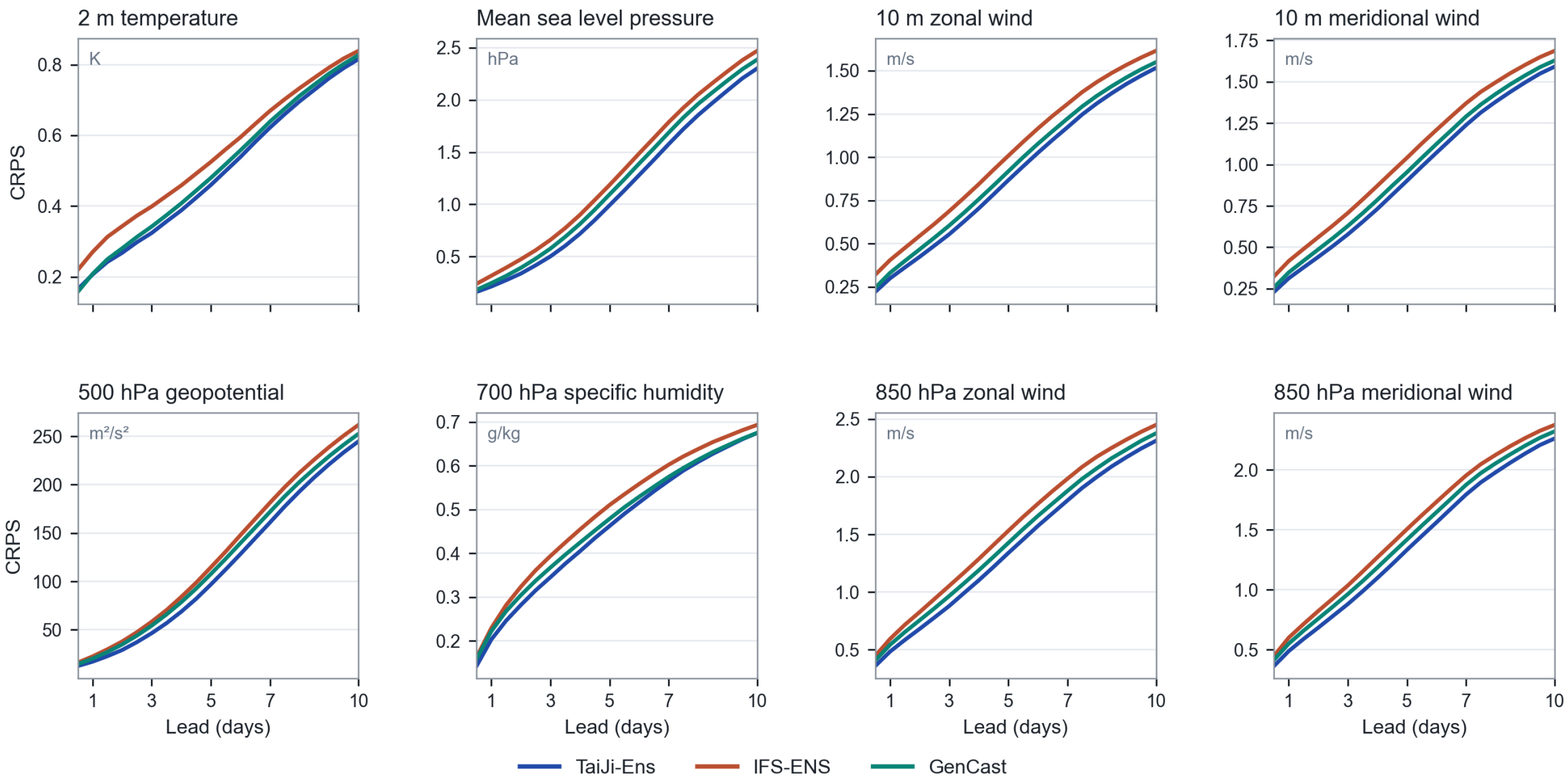

**Supplementary Fig. 4. Absolute fair CRPS for the eight predicted fields.** Global area-weighted means across the 144 paired starts for the three systems. The vertical axes show the physical units of each field. TaiJi-Ens and GenCast are verified against ERA5 and IFS-ENS against HRES-fc0.

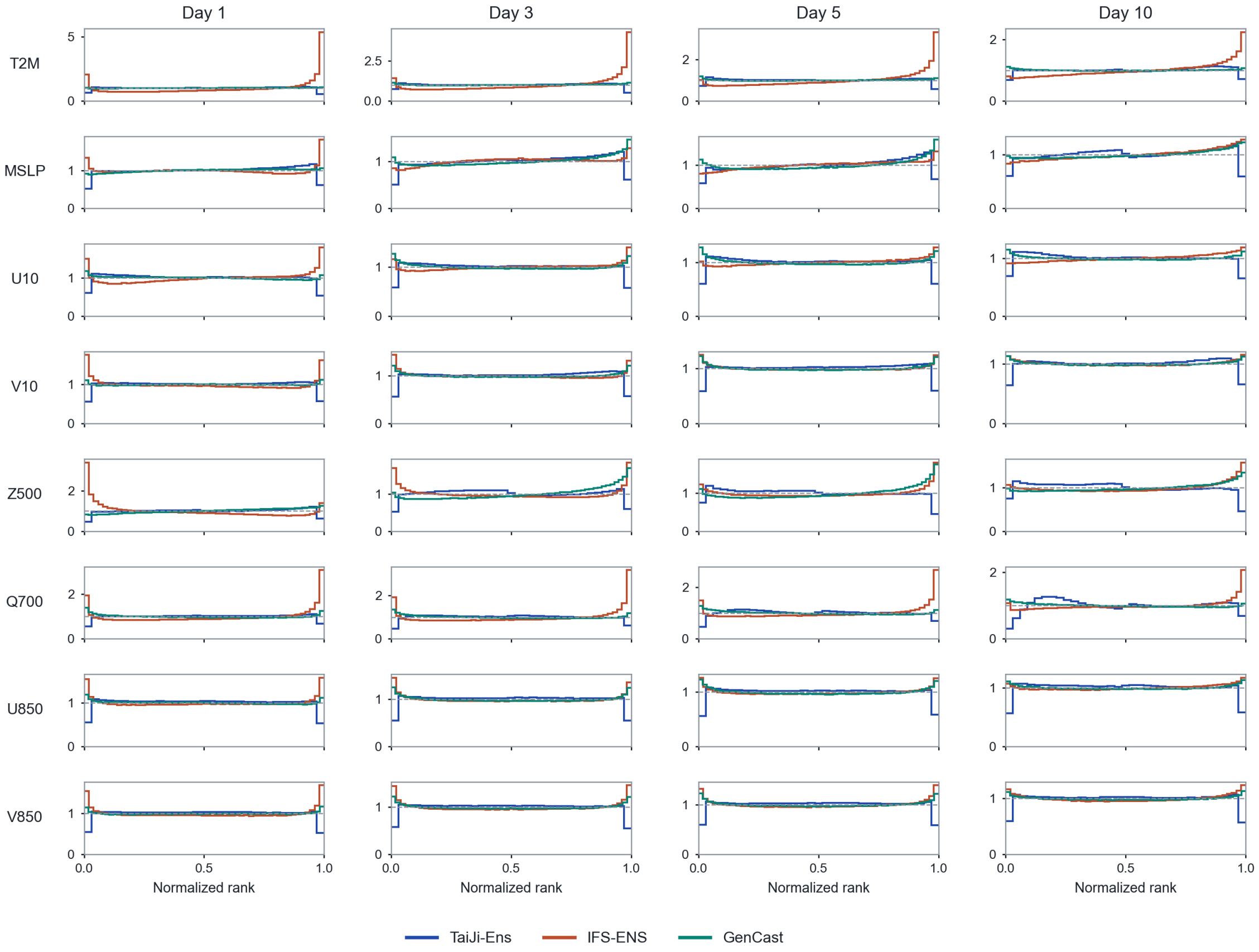

**Supplementary Fig. 5. Area-weighted rank histograms for the eight predicted fields at days 1, 3, 5 and 10 against each system’s primary analysis.** Frequencies are scaled to the expected uniform count, with tie weights divided across the admissible ranks. TaiJi-Ens frequencies stay close to the uniform count.

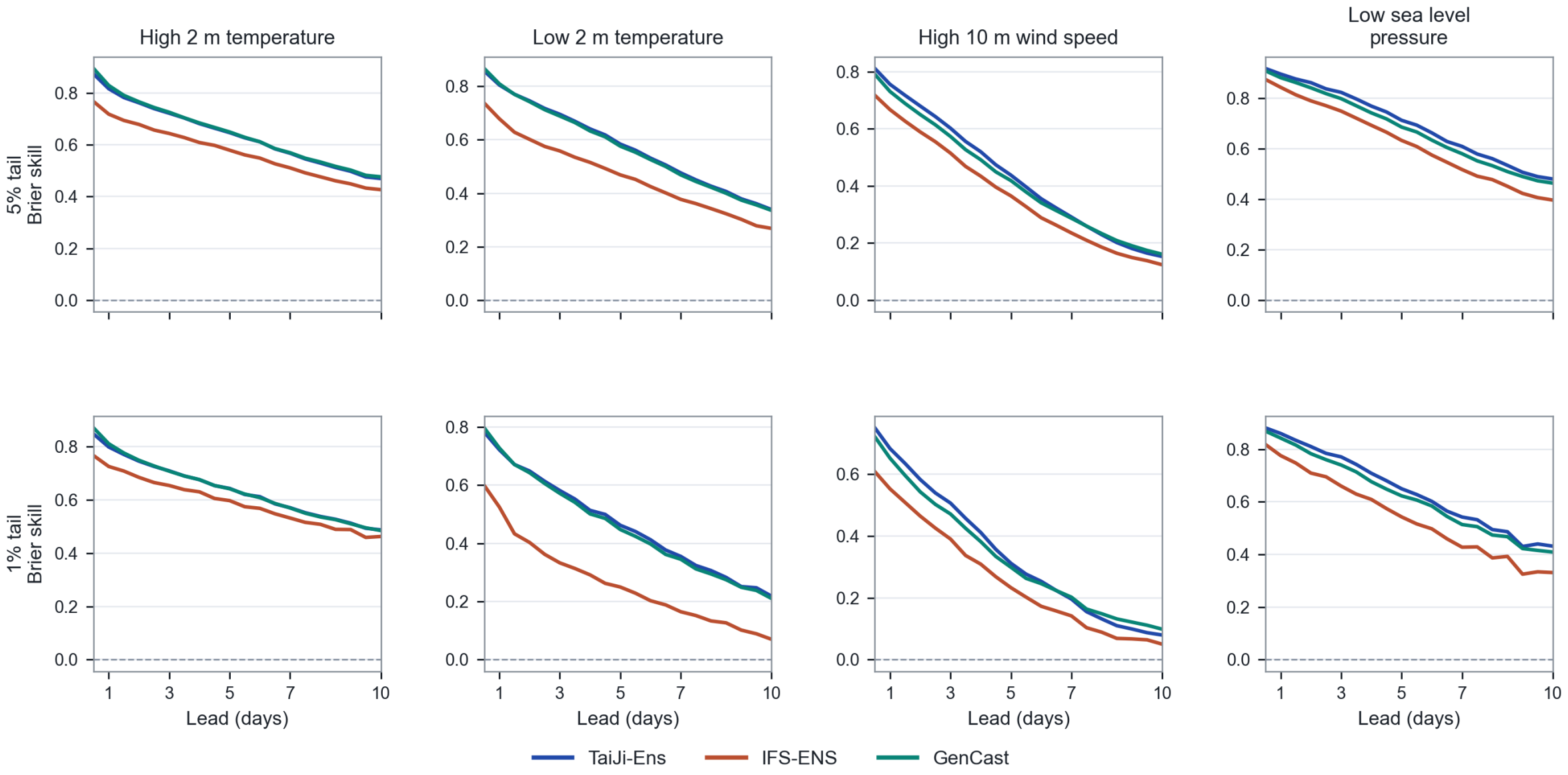

**Supplementary Fig. 6. Brier skill for extreme surface conditions.** Fair Brier skill for local 5% and 1% upper or lower tails of temperature, wind speed and pressure for the three systems, relative to the score of the observed event frequency. A percentile climatology is estimated for each verifying analysis from 743 held-out six-hourly timestamps.

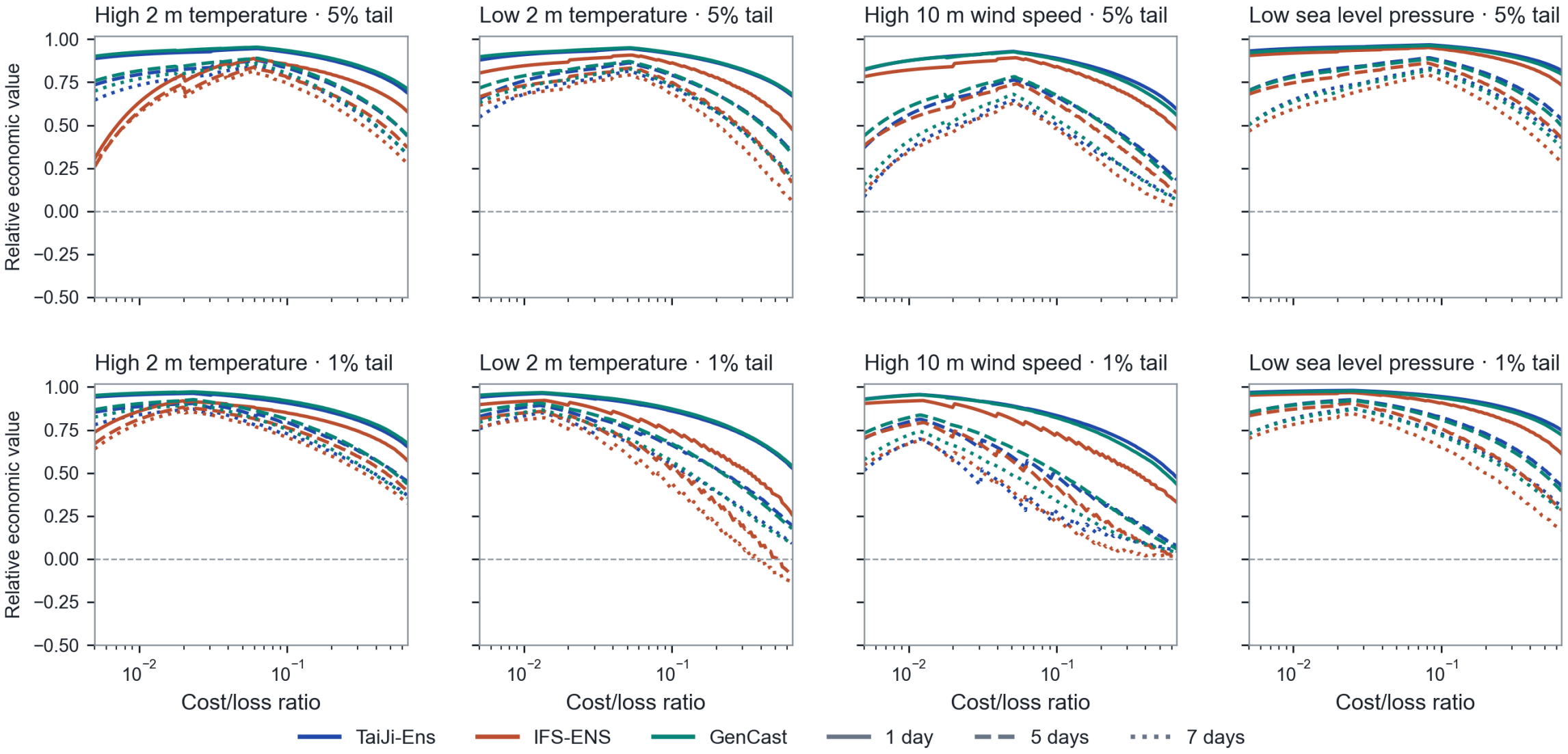

**Supplementary Fig. 7. Decision value across surface-event thresholds.** Relative economic value for high and low 2-m temperature, high 10-m wind speed and low mean sea-level pressure at the local 5% and 1% tails. Line styles denote day 1, 5 and 7 forecasts. A system acts when its ensemble event probability exceeds the cost-to-loss ratio. Each system uses its own analysis for thresholds and observations.

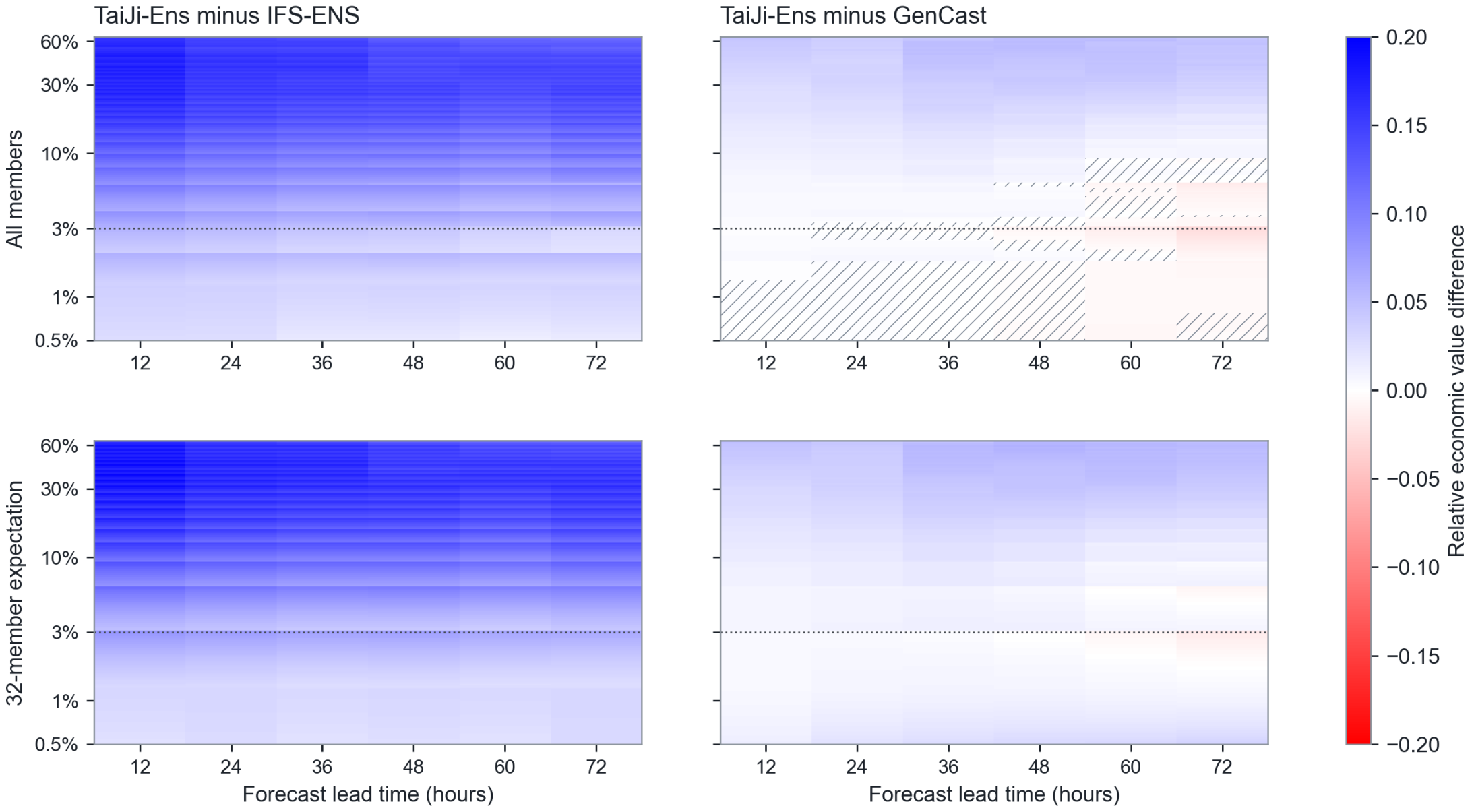

**Supplementary Fig. 8. Strong-wind decision value and ensemble size at 12–72 h.** Difference in relative economic value between TaiJi-Ens and each baseline for 10-m winds above the local 99th percentile at leads of 12–72 h. Baselines use all their members (top) and an expectation over random 32-member subsets (bottom). In the top row, hatching marks ratios whose pointwise paired 95% month-block interval includes zero. The dotted line marks the 3% cost-to-loss ratio. Blue indicates higher value for TaiJi-Ens.

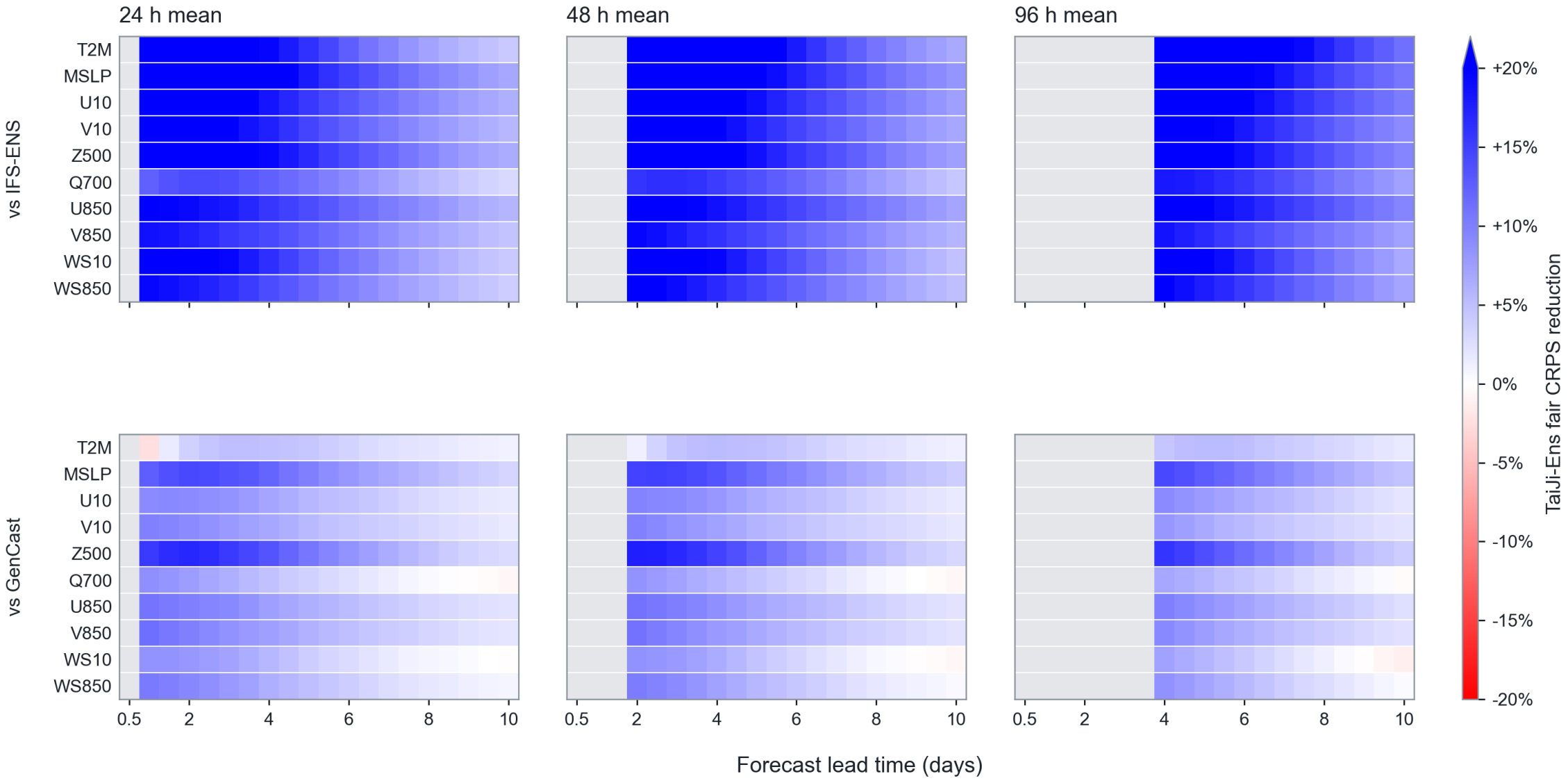

**Supplementary Fig. 9. Skill of trailing temporal averages.** Fair CRPS reductions of TaiJi-Ens over IFS-ENS (top) and over GenCast (bottom) after averaging the forecast members and verifying fields over 24, 48 and 96 h. Windows end at the plotted lead. Grey cells precede the earliest lead for which the full averaging window is available.

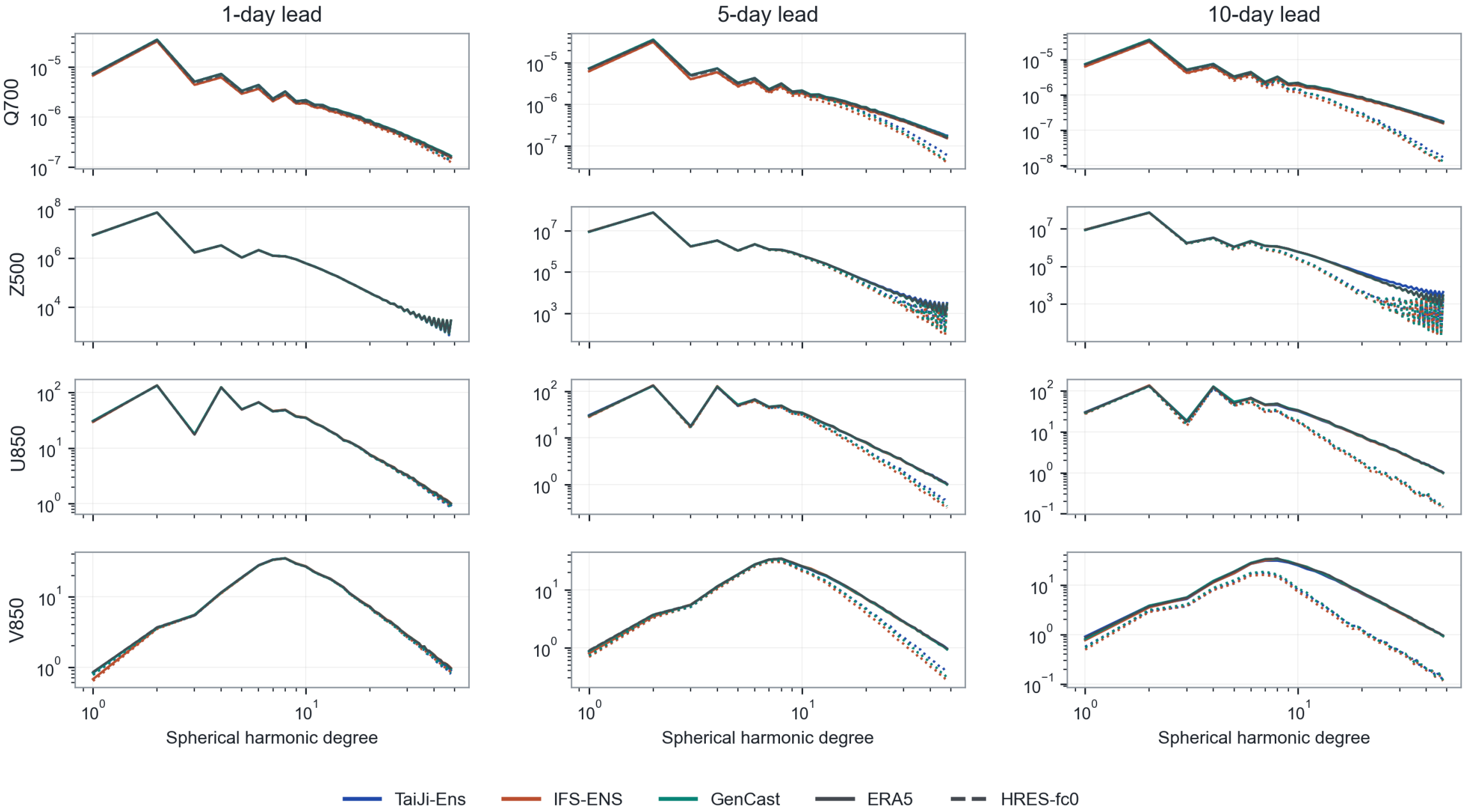

**Supplementary Fig. 10. Spherical harmonic spectra in the free atmosphere.** Power per degree for member fields, ensemble means and verifying analyses at days 1, 5 and 10 for 700-hPa humidity, 500-hPa geopotential and both 850-hPa winds. Solid forecast lines average eight evenly spaced members and dotted lines show the ensemble mean, across all 144 starts. Degree zero is omitted.

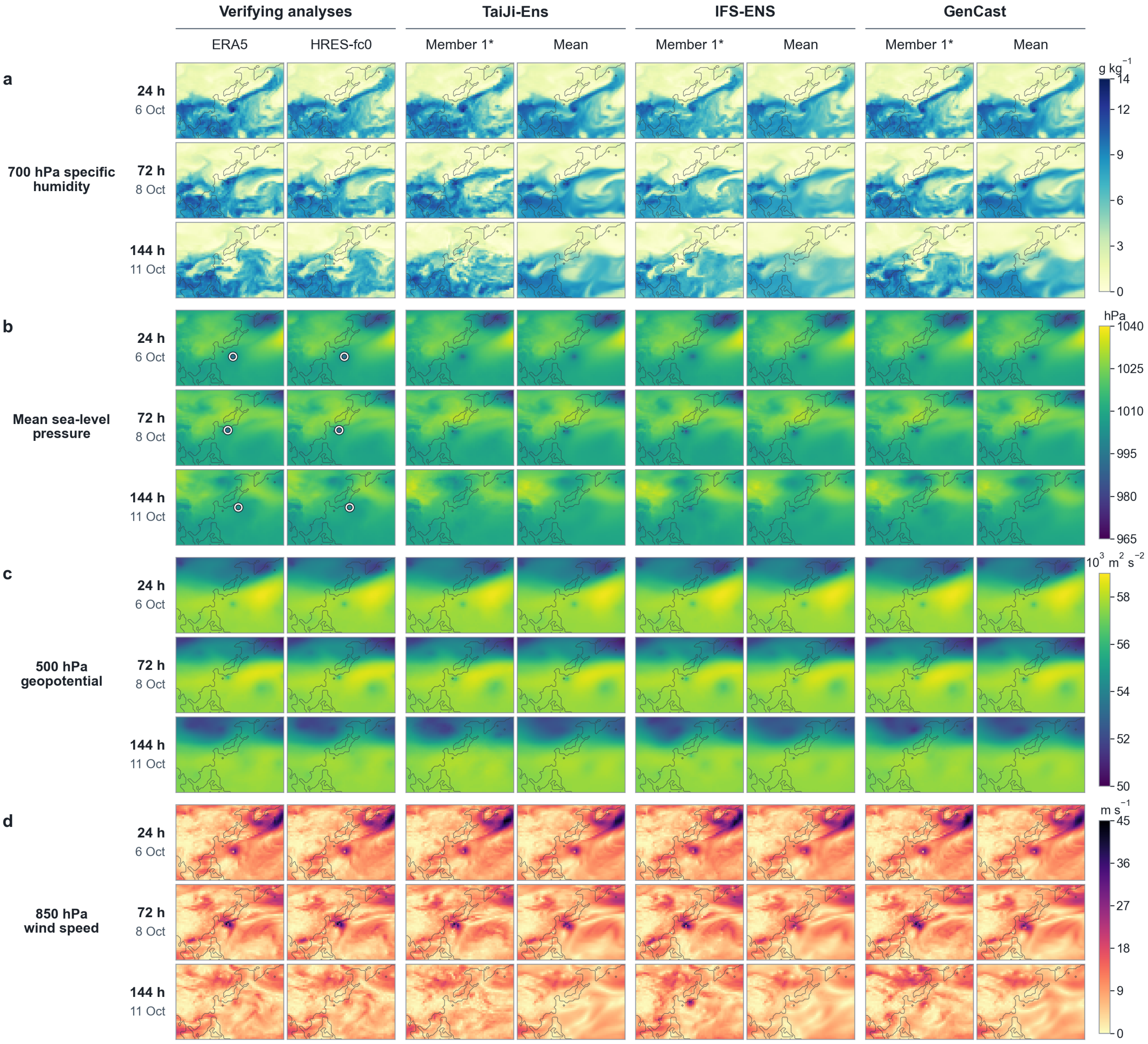

**e  Regional fair CRPS**  **TaiJi-Ens / IFS-ENS / GenCast**

| | Q700 (g kg$^{-1}$) | MSLP (hPa) | Z500 (m$^2$ s$^{-2}$) | WS850 (m s$^{-1}$) |
| --- | --- | --- | --- | --- |
| **24 h** | 0.241 / 0.315 / 0.262 | 0.212 / 0.358 / 0.272 | 17.8 / 27.9 / 24.1 | 0.501 / 0.644 / 0.532 |
| **72 h** | 0.438 / 0.527 / 0.488 | 0.524 / 0.539 / 0.726 | 43.2 / 49.0 / 65.1 | 0.863 / 1.049 / 1.040 |
| **144 h** | 0.653 / 0.784 / 0.659 | 1.092 / 1.191 / 1.096 | 96.0 / 100.8 / 97.6 | 1.201 / 1.394 / 1.339 |

**f  Global power spectra at 144 h**

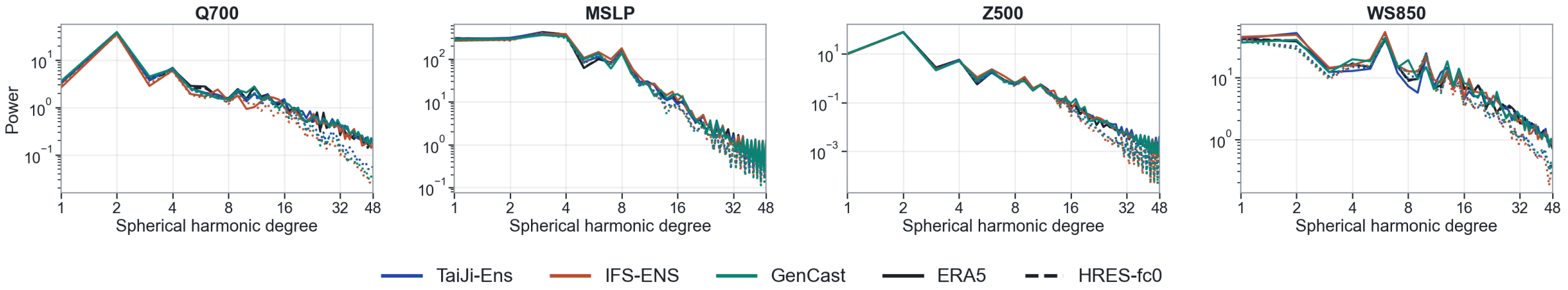

**Supplementary Fig. 11. Evolution of Typhoon Chan-hom from a single start.** a–d, Forecasts initialized at 12 UTC on 5 October 2020 and verified at 24, 72 and 144 h. Circles mark IBTrACS positions. Member 1* denotes first place in a retrospective ranking across all 12 field–lead pairs. Original IDs are 13 for TaiJi-Ens, 14 for IFS-ENS and 28 for GenCast. Mean wind speed is the magnitude of the mean wind vector. e, Regional fair CRPS uses all members, with ERA5 for TaiJi-Ens and GenCast and HRES-fc0 for IFS-ENS. At these leads TaiJi-Ens has the lowest regional fair CRPS for all four fields. f, Global power spectra at 144 h.

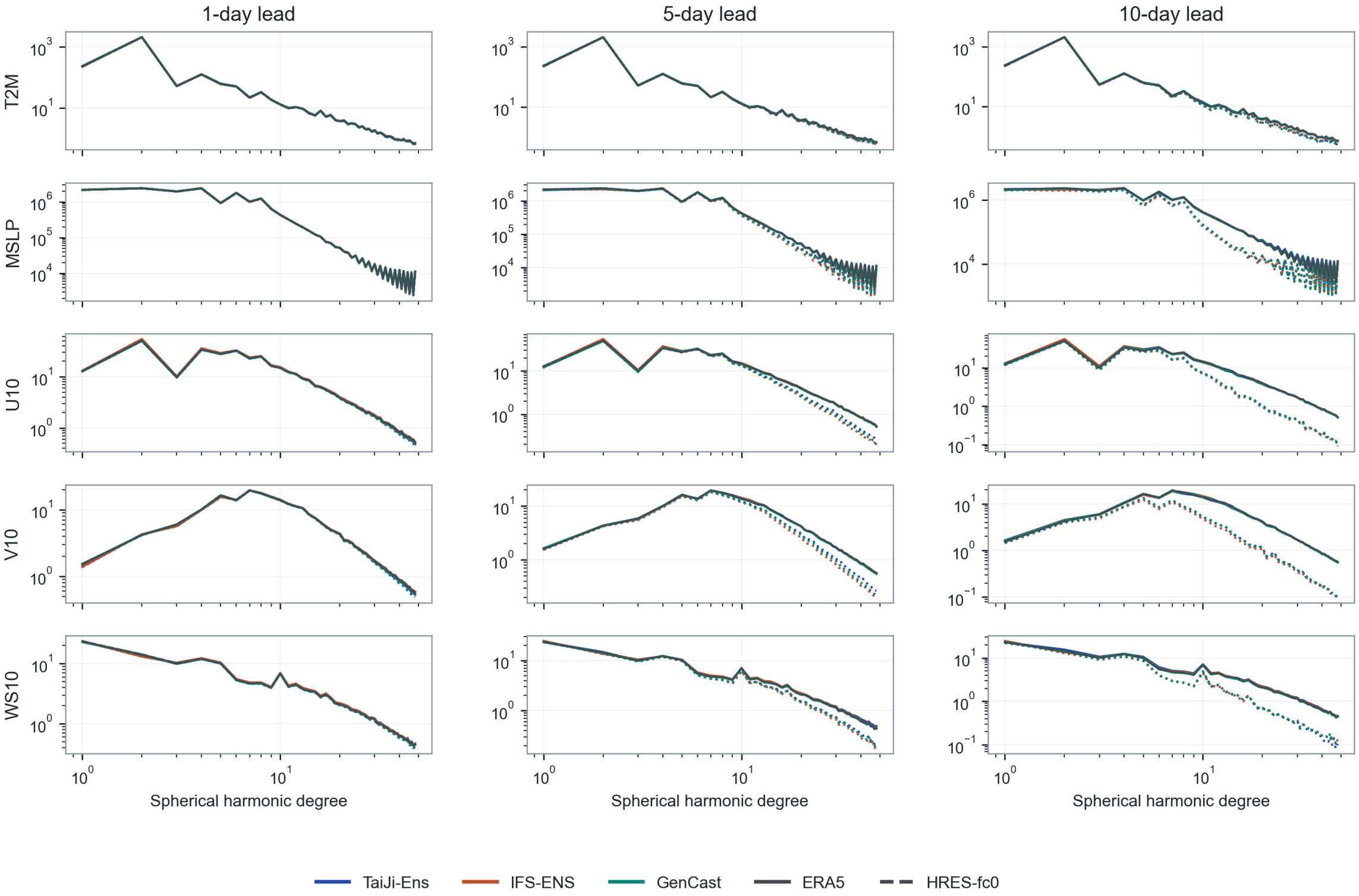

**Supplementary Fig. 12. Near-surface spherical harmonic spectra.** Spectra for 2-m temperature, mean sea-level pressure, both 10-m wind components and 10-m wind speed at forecast days 1, 5 and 10. Solid forecast lines average eight evenly spaced members and dotted lines show the ensemble mean, across all 144 paired starts.